\documentclass[11pt]{article}

\usepackage[margin=1in]{geometry}
\usepackage[T1]{fontenc}
\usepackage{graphicx,bm,amssymb,gensymb}
\usepackage{amsmath}
\usepackage[super,sort&compress,comma]{natbib}
\usepackage{authblk}
\usepackage{setspace}

\graphicspath{{./figures/}}

\usepackage[dvipsnames]{xcolor}
\usepackage[version=3]{mhchem}
\usepackage{makecell}
\usepackage{array}
\usepackage{float}
\usepackage{caption}
\usepackage{subcaption}
\usepackage{adjustbox}
\usepackage{colortbl}
\usepackage{booktabs}
\usepackage[hidelinks]{hyperref}

\definecolor{mycolor}{RGB}{169, 169, 169}
\title{\textbf{Stability and selective ion transport in amorphous cathode coatings for Na-ion batteries}}

\author[1,2]{Roberta Pascazio}
\author[1,2]{Vir Karan}
\author[1,2]{Bryant Li}
\author[1,2,*]{Kristin A. Persson}
\affil[1]{Department of Materials Science and Engineering, University of California, Berkeley, CA 94720, U.S.A.}
\affil[2]{Materials Sciences Division, Lawrence Berkeley National Laboratory, Berkeley, CA 94720, U.S.A.}
\affil[*]{Corresponding author: kristinpersson@berkeley.edu}

\date{}

\begin{document}

\maketitle

\begin{abstract}
Cathode degradation is known to limit cycle life in sodium-ion batteries (NIBs). At high operating voltages and elevated temperatures, oxygen loss contributes to this degradation by driving surface reconstruction, for example, from a layered cathode structure to resistive rock-salt or spinel phases. Protective coatings provide a strategy to mitigate this issue. Ideally, a coating should be simultaneously electrochemically and chemically stable, block \ce{O^{2-}} loss, and exhibit fast \ce{Na+} transport. To this end, we perform a high-throughput computational screening of over 200,000 candidate compounds from the Materials Project, applying sequential electrochemical stability and thermodynamic compatibility filters against representative NIB cathode and electrolyte compositions to identify promising coating chemistries. We use machine learning molecular dynamics (ML-MD) to evaluate \ce{Na+} and \ce{O^{2-}} diffusivity in promising materials and compare their performance to target diffusivity thresholds derived at practical coating thicknesses (1-10 nm) and oxygen-reservoir conditions. We find that polyanionic oxides bind \ce{O^{2-}} while leaving \ce{Na+} largely free to move. Among the materials investigated, those with the most favorable transport properties fall short of the oxidation stability threshold, revealing a trade-off between electrochemical stability and oxygen blocking.
\end{abstract}

\section{Introduction}\label{sec:intro}

Lithium-ion batteries (LIBs) remain the dominant technology for portable electronics and electric vehicles, combining high performance with relatively low cost.\cite{larcher2015towards}
However, the rapidly growing demand for electrochemical energy storage is also creating opportunities for battery chemistries that complement LIBs in different market segments, motivating the development of sodium-ion batteries (NIBs) as an alternative platform with distinct cost, resource, and performance characteristics.

In addition to offering potential safety advantages, NIBs benefit from the greater abundance of sodium and NIB cathodes can operate on earth-abundant transition metals such as iron, easing the overall cost and resource constraints.\cite{roberts2018re, radjendirane2024overview, palomares2012ion} 
Moreover, a significant portion of the manufacturing infrastructure and cell-architecture expertise developed over decades for LIBs also transfers to NIBs, facilitating their implementation in large-scale stationary energy storage applications.\cite{tian2020promises}

Despite these advantages, the electrochemical performance of NIBs remains limited at high operating voltages and temperatures due to several contributing factors, e.g., chemical incompatibility, mechanical degradation\cite{richards2016interface, cheng2022materials, roberts2018re} and electrochemical side reactions, such as the loss of oxygen from the electrode through the oxygen evolution reaction.\cite{wang2017unravelling, ren2023typical} As established for LIBs,\cite{pieczonka2013understanding, yang2010electrolyte, strehle2017role, jung2017oxygen} these side reactions in Na-ion batteries are linked to phase transitions: for instance, oxygen loss leads to surface densification of layered cathodes into rocksalt or spinel phases, increasing cell impedance and contributing to performance loss.\cite{richards2016interface, cheng2022materials, roberts2018re, or2022recent, chen2022oxide}
For these reasons, extending NIB cycle life requires a cathode surface that resists oxygen loss and side reactions, without compromising fast working-ion transport.

A common strategy to address these requirements is the employment of multifunctional protective coatings.\cite{jung2009enhanced, kweon2004effects, zhang2006effects, chen2010role} Like their Li-ion counterparts, these coatings are typically amorphous\cite{aykol2018oxidation,zhang2013structural,zhao2012ultrathin} and range from 1 to 10 nm in thickness.
Solution-based methods are compatible with scalable manufacturing, while atomic layer deposition (ALD)\cite{or2022recent, han2014atomic, roberts2018re, cheng2022materials}  enables precise thickness control and conformal coverage of cathode particles. \cite{cheng2022materials, grady2020emerging, zhao2012low, chen2002effect} However, even in the presence of protective coatings, many cells still exhibit significant degradation within relatively few cycles\cite{zhang2020direct} as a consequence of interfacial side reactions between cathodes and electrolytes,\cite{hu2013recent,li2017novel,xiao2019computational,cheng2020evaluation}
highlighting the need to understand, engineer and discover novel NIB coatings that can combine long-term cycling stability with fast ion transport, a process that can be accelerated through computational, high-throughput screenings.
Experimental screenings of candidate coating materials can be a challenging endeavor due to a variety of factors: (i) the complex interactions between cathode, coating, and electrolyte chemistries; (ii) the difficulty of directly probing solid-state ionic transport; (iii) the wide accessible chemical space, which is too large to explore exhaustively within a reasonable timeframe.
In this context, first-principles modeling offers an efficient alternative, making it possible to separate performance metrics, identify promising coating chemistries and derive materials design principles across a broad chemical space.\cite{aykol2016high, liu2019high, xiao2019computational, cheng2022materials, min2021virtual}

In this work, we build on previous screening work for alkali working ions\cite{aykol2016high, liu2019high, xiao2019computational, cheng2022materials, min2021virtual} to carry out a high-throughput computational screening of amorphous cathode coatings for NIBs, spanning the wide chemical space available in the Materials Project database.
We address this computational screening in two stages. In the first stage, candidate coatings are selected based on their thermodynamic properties and their electrochemical and chemical stability against cathodes and electrolytes.
In the second stage, we then evaluate \ce{Na+} and \ce{O^{2-}} transport for a set of promising compounds, highlighting effective NIB coating compositions that enable rapid \ce{Na+} transport while suppressing \ce{O^{2-}} diffusion, degradation reactions, and electronic conduction. We find that polyanionic frameworks kinetically decouple \ce{Na+} from \ce{O^{2-}}, binding oxygen to the polyanion while leaving \ce{Na+} free to move independently. In halides \ce{O^{2-}} does not couple to the framework, so both \ce{Na+} and \ce{O^{2-}} remain mobile and fast \ce{Na+} transport translates directly into oxygen transparency.
Combining stability analysis with these ionic transport descriptors, we derive design guidelines for amorphous cathode coatings, identifying the material properties required for different battery applications, and find a trade-off between thermodynamic stability and oxygen blocking.

\section{Screening pipeline}\label{sec:theory_workflow}

\begin{figure}[t!]
     \centering
     \includegraphics[width=0.85\textwidth]{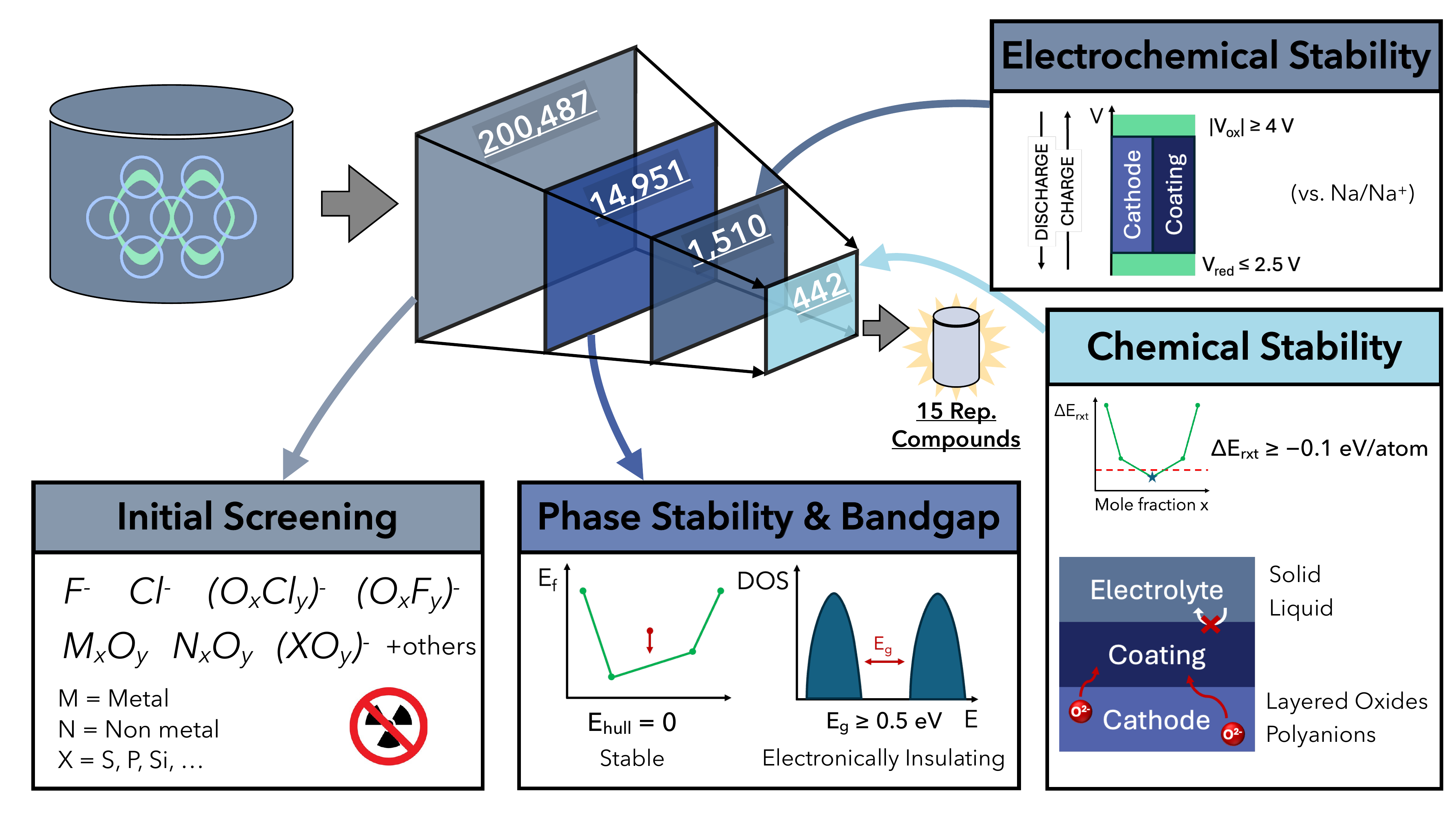}
     \caption{Representation of the thermodynamic assessment performed in the screening pipeline, divided into three tiers: \\
     \textbf{1. Initial screening and phase stability.} Radioactive, unstable compounds (energy above convex hull $E_{hull} > 0$ eV) and electronic conductors (band gap $E_g < 0.5$ eV) are excluded.\\
     \textbf{2. Electrochemical stability.} Compounds with reduction limit ($V_{red}$) above 2.5 V or oxidation limit ($|V_{ox}|$) below 4 V are ruled out at this stage.\\
     \textbf{3. Chemical stability.} Reactive compounds (reaction energy $\Delta E_{rxt} < -0.1$ eV/atom against cathode or electrolyte) are excluded.}
     \label{fig:pipeline}
\end{figure}

Fig.~\ref{fig:pipeline} illustrates the sequential high-throughput screening pipeline developed in this work to identify NIB cathode coating materials.

The candidate coating materials were initially retrieved from the 2025.09.25 version of the Materials Project (MP) database,\cite{jain2013commentary} excluding compounds containing radioactive elements. In the first stage of the screening pipeline, the thermodynamic assessment (tiers 1-3), materials in the database are evaluated against a set of DFT-based descriptors (phase stability, electrochemical windows, chemical reactivity against cathodes and electrolytes) to assess their thermodynamic and electrochemical stability against the operating conditions of a NIB.
Promising candidate compositions are then carried forward to the second stage of the pipeline, the kinetic assessment. Here, consistent with our focus on conformal coatings, which are more relevant for industrial applications,\cite{or2022recent, roberts2018re, han2014atomic} we evaluate the ionic diffusivities of the candidates in their amorphous form. Molecular dynamics simulations are used to calculate \ce{Na+} and \ce{O^{2-}} ionic diffusivities, assessing the ability of the amorphous coating to transport the working ion while retarding oxygen loss.

\subsection{Phase stability}\label{sec:phase}

By definition, a material on the convex hull of a given chemical space ($E_{hull} = 0$) is thermodynamically stable at low temperature, and it represents the lowest-energy phase(s) at that composition. Given the lack of a general thermodynamic description of amorphous phases, we use the energies of the corresponding crystalline phases as a proxy for trends in the relative stability of the amorphous candidates.

\subsection{Electrochemical stability}\label{sec:electrochem}

The electrochemical stability window provides valuable insight into coating performance in battery systems. Defined relative to a reference ion (here \ce{Na+}, the working ion), it represents the range of chemical potential over which a material is on the convex hull, and hence stable against Na exchange and decomposition. Beyond this window, the material can lower its free energy by inserting or extracting sodium, or by decomposing into other phases.\cite{richards2016interface, ong2008li} 

During cell cycling, the coating experiences a range of Na chemical potentials determined by the cathode’s state of charge. The coating is designed to support \ce{Na+} mobility, allowing it to take up or release sodium in response to the local sodium chemical potential. Once the imposed $\mu_{\mathrm{Na}}$ extends beyond the material’s intrinsic stability window, decomposition becomes thermodynamically favorable.\cite{tian2020promises} Since a coating that undergoes redox reactions may cause a loss of the surface protection during repeated cycling,\cite{zhang2013structural} we only consider compounds that remain electrochemically stable across a defined voltage range.

The electrochemical stability window has two boundaries: a reduction limit ($V_{red}$), reached on discharge, and an oxidation limit ($|V_{ox}|$), reached on charge. In this work, we adopt the notation employed by Aykol et al.\cite{aykol2016high, cheng2022materials}  
For a coating of composition A$_a$B$_b$C$_c$..., the reduction (cathodic) limit is the voltage at which the material first begins to accept Na ions. The corresponding reaction can be written as:

\begin{equation}\label{eq:discharge}
    \mathrm{A}_a\mathrm{B}_b\mathrm{C}_c\ldots + \delta\,\mathrm{Na^+} + \delta\,e^- \rightarrow [a\mathrm{A},b\mathrm{B},c\mathrm{C}\ldots\delta\mathrm{Na}]_{\mathrm{min}}
\end{equation}

where [aA,bB,cC...$\delta$Na] represents the compositions of the products, as determined from the stable phases in the relevant phase diagram, and the parameter $\delta$ denotes a dilute quantity of Na. This region defines the stability of [aA,bB,cC...] along the compositional path extending toward the Na node of the phase diagram. Here [aA,bB,cC...$\delta$Na] sits at the lowest $\mu_{Na}$ (the highest $V_{red}$).

A coating is therefore cathodically stable only when its reduction lies outside the cathode operating window, that is, when \(V_{red}\) in Eq.~\eqref{eq:discharge} falls below the cathode’s discharge cutoff in Fig.~\ref{fig:pipeline}. Under this condition, Na incorporation into the cathode remains energetically favored over reaction with the coating, preventing the coating from absorbing excess Na during cycling.\cite{aykol2014thermodynamic} Within this picture, the oxidation (anodic) limit is at the ``other end'' of the stability window: the voltage at which the material undergoes oxidative decomposition into one or more phases. The corresponding charge reaction can be expressed as:

\begin{equation}\label{eq:charge}
    \mathrm{A}_a\mathrm{B}_b\mathrm{C}_c\ldots \rightarrow \delta\,\mathrm{A}^{n+} + n\delta\,e^- + [(a-\delta)\mathrm{A},b\mathrm{B},c\mathrm{C}\ldots]_{\mathrm{min}}
\end{equation}

where A$^{n+}$ is the species that is extracted from the material. In this case, the coating is anodically stable if its oxidation potential lies above the cathode’s charge cutoff in Fig.~\ref{fig:pipeline}. For Na-containing compounds, we consider \ce{Na+} to be the extracted species because of Na’s high standard oxidation potential (2.71 V), as well as its high concentration and mobility within the coating. For Na-free compounds, we instead select the species that is the most easily oxidized (lowest standard reduction potential).\cite{cheng2022materials}
Following previously established protocols, in this framework ionic extraction is treated as a single-step, single-ion process, although the actual mechanism may involve multiple steps and/or ionic species.
Within this picture, the electrochemical stability can then be calculated from the Gibbs free energies of reaction. 
Further details on the computational methodology are provided in Section \ref{sec:si_electrochem} of the Supplementary Information and in Ref.~\citenum{cheng2022materials}.

\subsection{Chemical stability}\label{sec:chem}

The chemical stability of a cathode coating, defined by its reaction energy,\cite{xiao2019computational, richards2016interface} determines how readily a coating reacts with the adjacent cathode and electrolyte, and is therefore critical to its performance.  
In general, when two phases are brought into contact, they may react to form one or more equilibrium phases.\cite{richards2016interface}
For any pair of phases $c_a$ and $c_b$ (where $c_a$ and $c_b$ are the compositions of the two phases normalized by the numbers of atoms), all possible reactions take the general form $xc_a + (1-x)c_b \rightarrow c_{equil}$, with the mixing fraction $x \in [0,1]$ and $c_{equil}$ the lowest-energy phase equilibrium at the same overall composition as determined from the phase diagram. The mixing reaction with the highest thermodynamic driving force $\Delta E_{rxt}$, i.e., the most negative reaction energy, is then given by

\begin{equation}\label{eq:chem_stab}
   \Delta E_{rxt} = \Delta E[c_a, c_b] = \min_{x\in[0,1]} \{E_{pd}[xc_a + (1 - x)c_b]   - xE[c_a] - (1 - x)E[c_b]\}
\end{equation}

where $E_{pd}$ is the energy of the ground state structure (or phase equilibrium) at composition $c$ from the phase diagram. This approach identifies the most favorable possible reaction pathway. 

Under realistic battery operating conditions, real interfacial systems (such as the cathode/coating interface) are open to Na exchange during cycling.\cite{richards2016interface} For simplicity, in this work we do not treat this open-system behavior explicitly.
The computational methodology applied in this screening stage is further detailed in Refs.~\citenum{xiao2019computational, lacivita2019ab, richards2016interface}. 

\subsection{Diffusion analysis}\label{sec:diffusion}

We evaluate transport and stability from diffusion trajectories using Onsager transport models.\cite{cheng2024oxygen, fong2020transport, cheng2022materials, cheng2020evaluation} We refer to Section \ref{sec:si_diffusion_workflow} in the Supplementary Information for details on the generation of such trajectories. Once obtained, we fit both the self and cross-terms of the Onsager transport matrix\cite{fong2020transport} through the differential form of the Green-Kubo equation:
\begin{equation}\label{eq:G-K}
    L_{ij} = \frac{1}{6k_BTV} \lim_{t \rightarrow \infty} \frac{d}{dt}\left\langle \sum_\alpha[\mathbf{r}^i_\alpha(t)- \mathbf{r}^i_\alpha(0)] \cdot \sum_\beta[\mathbf{r}^j_\beta(t)- \mathbf{r}^j_\beta(0)]\right\rangle
\end{equation}
where $V$ and $T$ are the volume and temperature of the system, $\mathbf{r}^i_\alpha(t) - \mathbf{r}^i_\alpha(0)$ is the displacement of the $\alpha^{th}$ particle of species $i$ at time $t$. Readers are advised to refer to Karan et al.\cite{karan2026ion} for details on the specifics of the transport coefficient fitting. 

The ``self'' transport coefficients are related to conventional self-diffusion coefficients through: 
\begin{equation}\label{eq:lii_self}
    L_{ii}^{\text{self}} = \frac{D^i c^i}{k_BT}
\end{equation}

where $c^i$ is the concentration of species $i$ in the amorphous matrix being simulated, which we take to be the number density ($\frac{N_i}{V}$) of species $i$. 

In addition, to quantify the diffusion mechanisms of \ce{Na+} and \ce{O^{2-}}, we use two descriptors for correlated ion motion to describe transport, $f_i$ and $r_{i,j}$, defined as:
\begin{equation}\label{eq:f_i}
    f_i = \frac{L_{ii}}{L_{ii}^{\text{self}}}
\end{equation}

\begin{equation}\label{eq:r_ij}
    r_{i,j} = \frac{L_{ij}}{\sqrt{L_{ii}L_{jj}}}
\end{equation}

where $f_i$ quantifies the deviation in transport of ion $i$ in the amorphous phase when compared to the dilute limit (the ``self''-term), and $r_{i,j}$ quantifies the cross-ion coupling between ions $i$ and $j$ when compared to a geometric mean of the individual net transport coefficients of $i$ and $j$. 

Since room-temperature diffusion trajectories do not exhibit sufficient ion hop statistics to directly obtain the transport tensors, we perform simulations at elevated temperatures (1500-2500 K) and use the Arrhenius relation to extrapolate the self-diffusion coefficient $D^i$ to room temperature:

\begin{equation}\label{eq:arrhenius_relation}
    D^i = D^i_0 \exp(-E_a/k_BT)
\end{equation}

where $D^i_0$ is the Arrhenius pre-exponential factor and $E_a$ is the activation energy of ion diffusion, both of which are fit from $\log(D^i)$ vs $1/T$ curves. We account for the uncertainty of the $D$ values at each temperature in the linear fit by assigning the standard deviation of $\log D$ as the uncertainty of each averaged $D$. Using this framework, we obtain diffusion coefficients for both the working ion, \ce{Na+}, and \ce{O^{2-}}, denoted $D^{Na}_{300K}$ and $D^{O}_{300K}$. Since the Arrhenius relation does not apply to the cross-ion terms, we restrict the analysis involving $f_i$ and $r_{i,j}$ to our high-temperature data, specifically at 2500 K. For compositions that do not natively contain both Na and O, we add 1-2\% \ce{Na2O} as a dopant prior to the generation of molecular dynamics trajectories to allow for the computation of diffusion of both Na and O through the candidates we consider in this work. Further details can be found in Section \ref{sec:si_md} in the Supplementary Information. 

\subsubsection{Current density and overpotential}\label{sec:overpotential}

At high charge or discharge rates, a coating with low Na\(^+\) diffusivity requires a larger electrochemical potential gradient to sustain the Na\(^+\) flux imposed by the applied current, increasing the transport overpotential \(\Delta V\) across the coating. We can approximate this effect using the methodology adopted in previous work,\cite{xu2015lithium, laskar2017atomic} assuming (i) a constant electrochemical potential gradient, (ii) a uniform ion concentration across the coating, and (iii) that ion mobility is related to the diffusion coefficient through the Einstein relation:\cite{enculescu1997electrical, verhoogen1952ionic, cheng2022materials}

\begin{equation}\label{eq:overpotential}
    \Delta V = \frac{J l_c k_B T}{D^{i}_{300K}\, c^{i}\, q^2}
\end{equation}

where $J$ is the current density, $l_c$ is the coating thickness, $k_B$ is the Boltzmann constant, $T$ is the temperature, $D^{i}_{300K}$ and $c^{i}$ are the ion diffusivity and concentration in the coating, and $q$ is the elementary charge.
For a spherical cathode particle of radius $r$, the ionic current density $J$ through the coating (normalized by the cathode surface area and assuming full surface accessibility for ion intercalation) is expressed as:\cite{xu2015lithium}

\begin{equation}\label{eq:flux}
    J = \frac{\rho V_P C}{S_P t} = \frac{r \rho C}{3t}
\end{equation}

where $\rho$ is the cathode density, $C$ is the theoretical capacity, $V_P$ and $S_P$ are respectively the particle volume and surface area, and $t$ is the charge/discharge time.
In our case, since \ce{Na+} is the working ion of interest, substituting Eq.~\eqref{eq:flux} into Eq.~\eqref{eq:overpotential} yields the expression for the \ce{Na+} overpotential across the coating:

\begin{equation}\label{eq:final_eq}
    \Delta V = \frac{\rho V_PC}{S_P t}  \frac{l_ck_BT}{D^{Na}_{300K}c^{Na}q^2}
\end{equation}

From Eq.~\eqref{eq:final_eq}, we note that $\Delta V$ scales linearly with both $J$ and $l_c$ and inversely with $D^{Na}_{300K}$, providing a direct link between the ionic transport properties of the coating and its performance.

\subsubsection{Oxygen flux and transport time}\label{sec:flux_transport}

The \ce{O^{2-}} flux through the coating can be estimated through the Onsager transport formalism,\cite{cheng2024oxygen, fong2020transport, cheng2022materials} which states that the ionic flux of species $i$ is proportional to its chemical potential gradient:

\begin{equation}\label{eq:onsager}
    J^i = -L_{ii} \nabla\mu^i
\end{equation}

where $J^i$, $L_{ii}$, and $\nabla\mu^i$ are respectively the flux, Onsager transport coefficient, and chemical potential gradient of species $i$.
Under steady-state conditions the gradient is uniform across the coating, giving:

\begin{equation}\label{eq:onsager2}
    J^i = L_{ii}\frac{\mu^i_c - \mu^i_e}{l_c}
\end{equation}

where $\mu^i_c$ and $\mu^i_e$ are, respectively, the chemical potentials at the cathode and electrolyte interfaces. Computing the $L_{ii}$ coefficient, including correlated ion effects, at 300 K is not feasible for the amorphous phases we consider in this work due to insufficient hop statistics at lower temperatures. Hence, we ignore the $L_{ii}^{\text{distinct}}$ term, and so $L_{ii}$ reduces to its self-diffusion component:
\begin{equation}\label{eq:self_diffusion}
    L_{ii} \approx L_{ii}^{\text{self}} = \frac{D^i c^i}{k_B T} = 
    \frac{D^i_0 \exp(-E_a/k_BT)\, c^i}{k_B T}
\end{equation}

where $c^i$ is the concentration of species $i$ in the coating, while $E_a$ is the activation energy for diffusion. The room temperature value $L_{ii}^{300K}$ is then obtained by extrapolating $L_{ii}$ values computed at different elevated temperatures and fitting Eq.~\eqref{eq:self_diffusion} through an Arrhenius fit.  

Although oxygen can appear at the cathode surface in several reactive states, we here use lattice \(\mathrm{O^{2-}}\) as a proxy for oxygen transport through the coating. We use the diffusivity of oxide ions (\ce{O^{2-}}) to screen coatings for their ability to impede oxygen transport. For a given coating thickness and oxygen chemical potential gradient, lower oxide-ion diffusivity is expected to favor oxygen retention when oxide-ion transport through the coating limits oxygen loss. Both rocksalt and spinel surface phases can form; here we model spinel \ce{Ni3O4}, which is thermodynamically preferred and gives a conservative estimate of oxygen retention. The time required for \ce{O^{2-}} to diffuse through the coating and densify a surface shell of volume $V_s$, follows directly from Eqs.~\eqref{eq:onsager2} and \eqref{eq:self_diffusion}:

\begin{equation}\label{eq:t_equation}
    t = \frac{n\, V_s\, c^O_{max}}{S_c\, J^O}
\end{equation}

where $n$ is the fraction of lattice \ce{O^{2-}} released through oxygen evolution during the surface densification reaction and $c^O_{max}$ is the upper bound value of the \ce{O^{2-}} concentration in the cathode surface layer.
Using the protocol defined by Cheng et al.,\cite{cheng2022materials} we express the shell volume as $V_s = \frac{4\pi}{3}[r^3-(r-l_s)^3]$ and the surface area of the coated particle as $S_c = 4\pi(r+l_c)^2$, where $l_s$ is the 
thickness of the densified surface layer. Eq.~\eqref{eq:t_equation} can be expanded to:

\begin{equation}\label{eq:t_equation2}
    t = \frac{n\left[r^3-(r-l_s)^3\right]}{3(r+l_c)^2}\,
        \frac{c^O_{max}\, l_c}{L_{OO}\!\left(\mu^O_c - \mu^O_e\right)}
\end{equation}

As $r \gg l_s,\, l_c$, the first term in Eq.~\eqref{eq:t_equation2} is effectively 
constant for a given $r$ of the cathode particle, and the coating's oxygen-blocking 
performance is mainly controlled by $L_{OO}$, $l_c$ and the driving force $\mu^O_c - \mu^O_e$ across the coating.
Further details on the computational background can be found in Ref.~\citenum{cheng2020evaluation}.

\section{Results \& Discussion \label{sec:results}}

The 2025.09.25 version of the MP database\cite{jain2013commentary} contains 200,487 materials at the GGA/GGA+U level of theory. Following previous screening protocols,\cite{aykol2018thermodynamic, cheng2022materials, zheng2014functioning} we restrict this pool to non-radioactive, thermodynamically stable compounds (i.e., on the convex hull, $E_{hull}$ = 0), selected using $E_{hull}$ values given in the MP database,\cite{jain2011formation, jain2013commentary} and to electronically insulating materials (bandgaps $E_g$ $\geq$ 0.5 eV), which can suppress electron transfer between the cathode and the electrolyte and limit electrolyte oxidation at high operating voltages.\cite{zheng2014functioning} 
Of the initial 200,487 materials, 14,951 candidates survived this first screening tier; we grouped them into eight categories based on anion chemistry: polyanionic oxides, fluorides, chlorides, oxyfluorides, oxychlorides, metal oxides, nonmetal oxides, and other materials.

\subsection{Electrochemical stability screening}\label{sec:echem_results}

For the electrochemical stability screening, we calculated the electrochemical stability windows of the candidate coatings using a well-established protocol,\cite{richards2016interface, cheng2022materials, aykol2016high, lacivita2019ab, xiao2020understanding} drawing on data from the Materials Project \texttt{PhaseDiagram}\cite{gunter2012community, jain2013commentary} module in \texttt{pymatgen},\cite{ONG2013314} restricting all queries to GGA/GGA+U-level entries only.

The calculated stability windows for the selected coating materials are shown in Fig.~\ref{fig:ec_screening}, with the limiting anodic and cathodic reactions listed in the supplementary data file \path{na_coatings_full_database.csv}. For each category, the electrochemical stability limits are shown as two violin plots, with oxidation limits on the left and reduction limits on the right.
 
\begin{figure}[h!]
     \centering
     \includegraphics[width=0.68\textwidth]{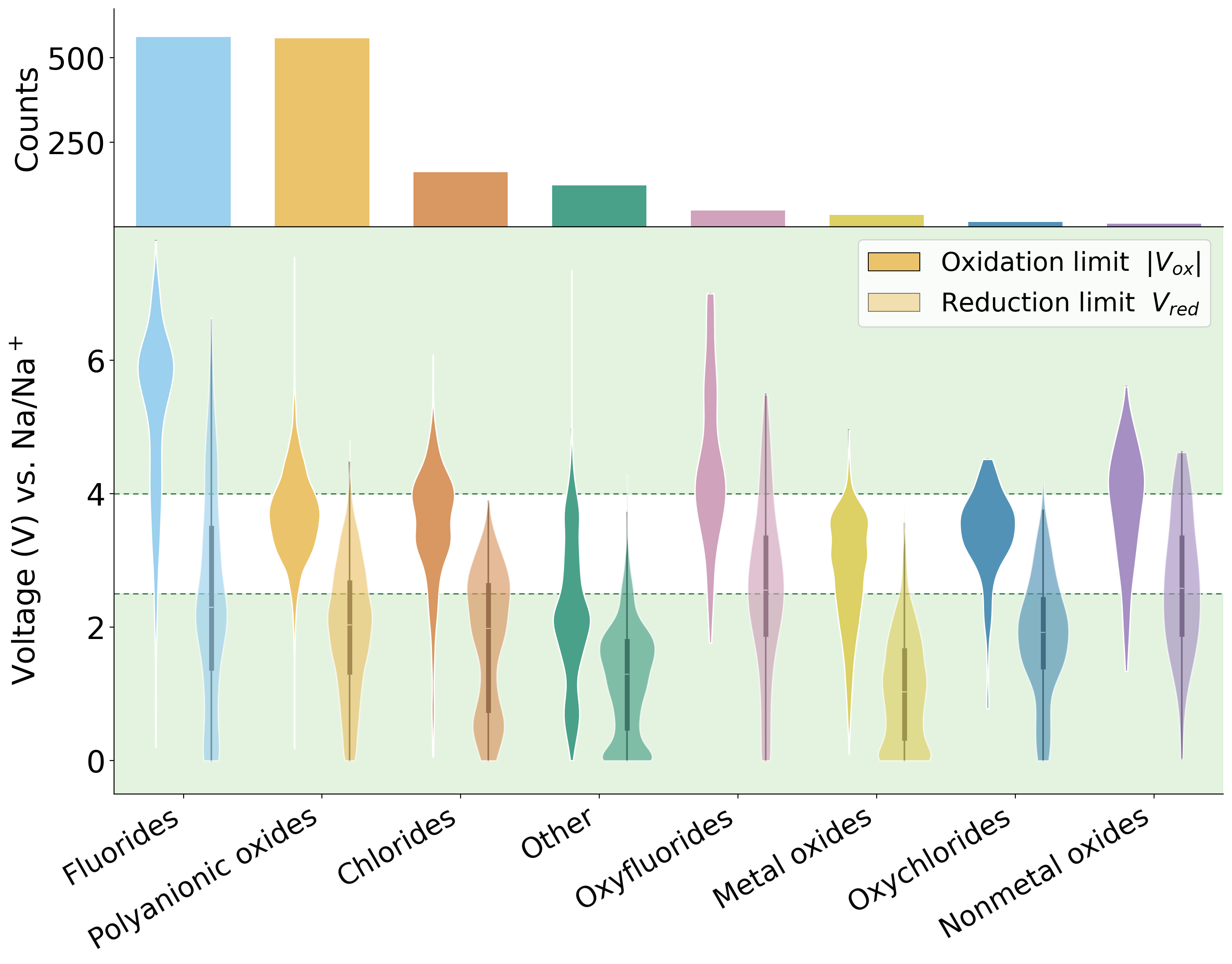} \caption{(Top) Count of candidates passing the electrochemical stability descriptor and (bottom) violin plot distribution of the reduction and oxidation limits for the candidates in each category with $V_{red} < |V_{ox}|$, before the stability thresholds are applied. The horizontal dashed lines represent the stability window thresholds. Left: oxidation limits (darker), right: reduction limits (lighter).
     }
     \label{fig:ec_screening}
\end{figure}

Comparison of the calculated electrochemical stability windows of Na- and Li-based compounds\cite{lacivita2019ab, cheng2022materials} reveals a systematic shift to lower voltages for the Na-based compounds: both their reduction and oxidation limits versus Na/\ce{Na+} occur at lower potentials than those of the corresponding Li-based compounds versus Li/\ce{Li+}, resulting in greater stability under reducing conditions but lower stability under oxidizing conditions for the Na-based compounds.
This trend is consistent with the standard reduction potential for \ce{Na+(aq) + e- -> Na(s)} lying 0.33 V above that of Li, although a rigorous comparison is not directly applicable due to the solvent and concentration-dependence of half-cell reduction potentials.\cite{ong2011voltage, lacivita2019ab}

Nevertheless, the electrochemical stability windows in Na follow trends similar to those observed in Li across all material classes: fluorides exhibit the widest windows, combining high oxidation potentials with low reduction potentials, and are generally the most stable compounds at high voltages.
In general, the reduction limit of a coating is controlled primarily by the presence of reducible cations other than the alkali working ion (\ce{Na+}): compounds containing transition-metal (TM) cations, for example, are reported to show poor stability against reduction.\cite{tian2020promises} 
This explains the reduced cathodic stability of TM-containing compounds relative to their TM-free analogues (e.g., \ce{NaZr_2(PO_4)_3} vs. \ce{Na_3PO_4}).\cite{lacivita2019ab} 
The oxidation limit follows a more complex reasoning: since cations in the coating are fully oxidized, the anodic limit is instead governed by oxidation of the anion, with higher anion electronegativity correlating with larger oxidation voltages. 
This trend is supported by the calculated data: fluorides show excellent anodic stability, with oxidation limits typically exceeding 5 V vs. Na/\ce{Na+}, and polyanionic compounds rank next, below the fluorides but above the remaining classes. The coating’s resistance to oxidation arises from strong covalent bonds between oxygen and main-group elements such as P, Si, and B, which stabilize the polyanion framework.\cite{lacivita2019ab, tian2020promises}
The same electronegativity argument explains the poor performance of sulfides and selenides, whose oxidative breakdown is predicted to occur at low oxidation limits, in line with the relatively low electronegativity of the chalcogen anions and the versatility of their valence electron shell across oxidation states from $-2$ to $+6$.\cite{lacivita2019ab} Sulfides, nitrides, phosphides, and metal oxides accordingly exhibit lower oxidation limits.\cite{richards2016interface}

We also find that the anodic limit of most compounds is set by that of the corresponding binary compound or, for mixed-anion materials, by the least stable related binary.\cite{richards2016interface}
Compounds with strongly bound polyanions, such as the phosphite \ce{NaPO3}, are the exception: Na extraction must be accompanied by dissociation of the polyanion, which raises their oxidation limit above that of the binary oxide.
This stabilization is central to identifying coatings and conductors with good anodic stability,\cite{xiao2019understanding, xiao2019computational} and motivates the focus on polyanionic materials in this screening.

In Na-ion batteries, the experimentally reported electrochemical stability windows of most common cathode materials range between 2 and 4.5 V vs.  Na/\ce{Na+},\cite{jiang2019composition, hao2022developing, tian2020promises, talaie2015structure, sun2024achieving, jang2014cyclic} reaching above 5.0 V vs. Na/\ce{Na+} under appropriate compositional design.\cite{wang2020high}
For a coating to be cathodically stable, it must remain stable at Na potentials beyond the electrochemical stability window of the corresponding cathode.\cite{richards2016interface} $V_{red}$ in Eq.~\eqref{eq:discharge} should therefore lie below the discharge cutoff voltage of the cathode (as shown in Section~\ref{sec:electrochem}).
However, the thermodynamic reduction limit does not necessarily correspond to the experimentally observed onset of reduction. If the reduction reaction is kinetically hindered, the material may remain metastable at potentials below its calculated equilibrium reduction potential. We therefore use 2.5 V as the practical lower-bound screening criterion for $V_{red}$.
Similarly, a cathode coating is thermodynamically stable against oxidation during charge if its oxidation limit, $|V_{ox}|$, exceeds the cathode operating voltage. We therefore adopt $|V_{ox}|=4.0$ V as a thermodynamic screening threshold: the reported upper limits of up to 4.5 V account for the polarization overpotential.\cite{cheng2022materials}

Figs.~\ref{fig:pipeline} and~\ref{fig:ec_screening} summarize the chosen voltage ranges and the numbers of compounds for each category of materials that pass the electrochemical stability screening.  
Overall, this tier returned 1,510 compounds for further consideration.
As discussed above, the stability windows of Na-based compounds are systematically shifted to lower voltages relative to their Li analogues. Since we retain the oxidation criterion of the Li-based screening ($|V_{ox}| \geq 4$ V),\cite{cheng2022materials} this shift makes the criterion more demanding for Na compounds, and only those with the highest intrinsic oxidation stability, namely fluorides and polyanionic oxides, pass this tier most successfully. 

\subsection{Chemical stability screening}\label{sec:chem_results}

NIB cathode coatings have been reported to react both with cathodes and electrolytes, forming secondary phases at both the cathode/coating and coating/electrolyte interfaces.\cite{or2022recent, lacivita2019ab} To address this, we screen for interfacial chemical stability, selecting only cathode coatings that are inert to reactions with common NIB cathodes and electrolytes. Solid-state reaction energies $\Delta E_{rxt}$ are calculated using the \texttt{InterfaceReaction} tool in the Materials Project, which employs DFT-computed energies of reactants and products. Since lower $\Delta E_{rxt}$ values correspond to higher reactivity, we set the reactivity threshold at $\Delta E_{rxt} \geq -0.1$ eV/atom to prioritize more inert compounds.
We first calculate $\Delta E_{rxt}$ against five representative cathode materials: layered \ce{NaNi_{0.33}Mn_{0.33}Co_{0.33}O_2} (NMC), \ce{NaNi_{0.25}Mn_{0.375}Fe_{0.375}O_2} (NMFO) and \ce{NaCoO_2}, polyanionic \ce{Na_3V_2(PO_4)_2F_3} (NVPF), and NASICON \ce{Na_3V_2(PO_4)_3} (NVP).\cite{guo2024sodium, abraham2020comparable, peters2021environmental, wang2018layered, yabuuchi2014research, kim2012electrode, doeff1993electrochemical, zhou2021sodium, singh2021chemical, chen2017challenges}
Following the work by Cheng et al.,\cite{cheng2022materials} we consider both the fully sodiated cathodes and the half-sodiated cathodes (to account for discharge state and charge state, respectively) and select the lowest overall reaction energy, which we denote as $\Delta E^{cathodes}_{rxt}$. 
This cathode screen returned 700 distinct compositions, with fluorides and polyanionic oxides contributing the largest numbers of candidates (291 and 288, respectively).
We find that compared with other cathodes, \ce{NaNi_{0.25}Mn_{0.375}Fe_{0.375}O_2} exhibits the highest reactivity both in its discharge and in its charge states, and its highly reactive discharge state accounts for the removal of most candidates.
Polyanionic cathodes (NVP, NVPF), on the other hand, display good compatibility with a wide range of candidates, including sulfides, selenides and halides.
Among all candidates, the least reactive candidates across cathode types include the perrhenates \ce{AReO4} (A = K, Rb, Cs), which all reach $\Delta E^{cathodes}_{rxt} = -0.024$ eV/atom. In particular, this value is set by the desodiated \ce{Na_{0.5}Ni_{0.25}Mn_{0.375}Fe_{0.375}O_2} cathode, and the compounds are otherwise fully inert toward every cathode considered. The strong performance of the perrhenates is consistent with their cation chemistry, which pairs large, electropositive alkali cations with small, highly charged \ce{Re^{7+}} centers. Because Re is already in its highest common oxidation state (+7), further oxidation of perrhenates is expected to involve the oxygen sublattice, potentially leading to oxygen evolution and decomposition.
Metal oxides show the lowest overall reactivity, with 94\% of electrochemically stable metal oxides meeting the chemical stability threshold, whereas nonmetal oxides are the most reactive, and none of the candidates (0 of 9) meets the stability criterion.
Prior studies have shown that fluorides and chlorides react more readily with oxides,\cite{cheng2022materials} which is consistent with oxides being widely adopted as coating materials.\cite{richards2016interface, cheng2020evaluation, cheng2024oxygen, xiao2019computational}
Binary oxides that pass this screen (e.g., \ce{HfO_2}) show notably lower reactivity than chalcogenides. None of the chalcogenides satisfy the screening criteria, consistent with previous reports:\cite{lacivita2019ab} even the most reactive metal oxides ($\Delta E_{rxt} \approx -0.10$ eV/atom) are less reactive than the least reactive sulfides ($-0.20$ eV/atom) and selenides ($-0.13$ eV/atom).
\\

In a second screen, we then calculated the lowest reaction energy $\Delta E^{electrolytes}_{rxt}$ between the candidate compounds and representative NIB electrolyte compositions: \ce{Na_3PS_4}, NASICON \ce{Na_3Zr_2(SiO_4)_2(PO_4)}, $\beta$-\ce{Al_2O_3}, and \ce{NaClO_4}.\cite{jang2014cyclic, cheng2023electrolyte, hou2023weak, tian2017compatibility, wenzel2016interfacial, stradi2017method, xiao2019computational, lalere2014all, ma2019room, yang2021nasicon, khireddine1997optimization, fergus2012ion, aono1990ionic, arbi2007lithium, fu1997fast} We account for \ce{NaPF6}, a widely used salt in nonaqueous electrolytes, through its decomposition product \ce{HF}. We calculate and report coating reactivity with \ce{HF} but omit it from the screening criteria because it would eliminate most candidates.  Unsurprisingly, fluorides constitute the only category that satisfies the stability requirements against \ce{HF} (for 17 of 561 electrochemically stable fluorides).\cite{kim2015surface}

Overall, the electrolyte reactivity screen returned 943 materials for further analysis.  
Fluorides and chlorides show the lowest overall reactivity, with nearly 80\% of candidates meeting the chemical stability threshold, whereas metal oxides are the most reactive, with only 9\% of candidates satisfying the criterion; oxides, however, remain considerably more stable than chalcogenides.

Among all electrolytes, \ce{Na_3PS_4} exhibits the highest reactivity, particularly against oxygen containing compounds (including polyanionic oxides), driven by the energetically favorable formation of \ce{Na_3PO_4}, \ce{Na_2SO_4}, and transition-metal sulfides from reaction of the \ce{PS_4} groups with oxygen-containing candidate coatings.\cite{richards2016interface}
By contrast, electrolytes containing phosphate groups (e.g., NASICON) show the lowest reactivity among the tested electrolytes, and phosphates such as \ce{TmPO_4} are among the candidates most broadly compatible across electrolyte types. 
The low reactivity of phosphates toward electrolytes is a well-known feature of these materials.\cite{lacivita2019ab} Overall, this screening procedure returns 442 materials that meet the chemical compatibility criteria for both electrodes and electrolytes.

\begin{figure}[t!]
     \centering
     \includegraphics[width=\textwidth]{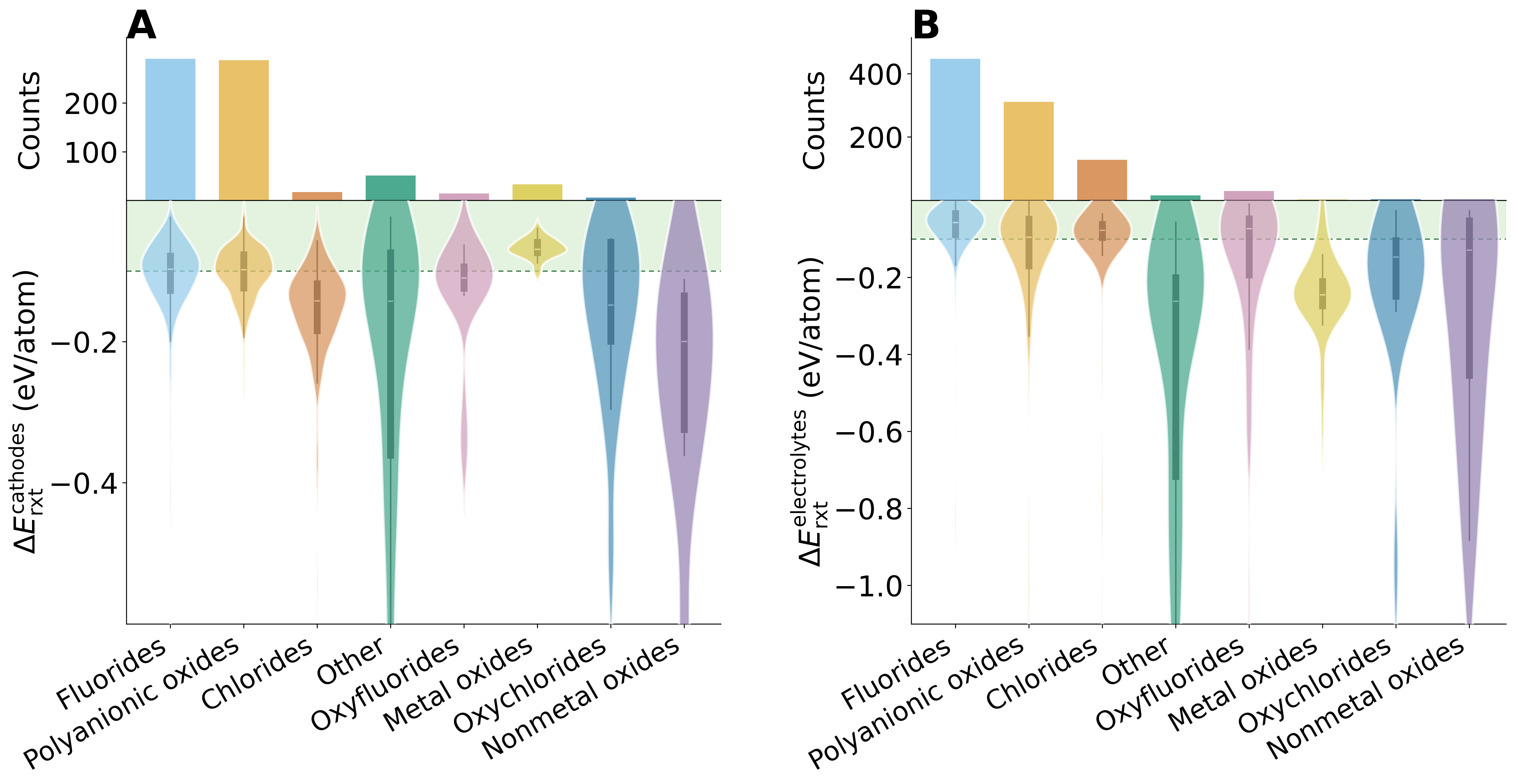}
     \caption{(A) Materials count and violin plot of the reaction energy $\Delta E_{rxt}^{cathodes}$ for each category passing the electrochemical stability descriptor, alongside a histogram of compounds by category. (B) Materials count and violin plot of the reaction energy $\Delta E_{rxt}^{electrolytes}$ for each category passing the electrochemical stability descriptor, alongside a histogram of compounds by category.}
     \label{fig:final_mats_combined}
\end{figure}

In Fig.~\ref{fig:final_mats_combined}, we plot the computed $\Delta E^{cathodes}_{rxt}$ and $\Delta E^{electrolytes}_{rxt}$ for each category passing the electrochemical stability descriptor.
Among the 442 compounds that pass both the cathode and electrolyte screens, fluorides make up the largest share ($\sim 61\%$), followed by polyanionic oxides ($\sim 34\%$), with phosphate-based compounds representing a substantial fraction of the stable polyanionic oxides. This trend is consistent with the well-known inductive effect of polyanions:\cite{pascazio2025toward, li2024voltage, tian2020promises} the covalent bonding between oxygen and the nonmetal cation in the polyanion stabilizes the oxygen and widens the electrochemical window of these materials, particularly their oxidation limits.\cite{xiao2019computational, arbi2007lithium, deng2017enhancing} The supplementary data file \path{na_coatings_full_database.csv} lists the calculated reaction energies for all candidates, including the 442 compounds that pass the screening criteria. Additional information on the number of compounds in each category that pass the chemical reactivity tier can be found in Section~\ref{sec:si_compositionvschem}.

We emphasize that the chemical and electrochemical stability results presented here are based on thermodynamic calculations at 0 K and should therefore be interpreted as a guide to likely stability trends rather than as absolute predictions of interfacial behavior.\cite{tang2018probing} In particular, they do not account for kinetic limitations or finite-temperature effects.

\subsection{Ion diffusion analysis}\label{sec:ion_diff} 
Besides providing facile \ce{Na+} diffusion pathways, an optimal cathode coating should block \ce{O^{2-}} diffusion such that the oxygen-loss-induced cathode surface reconstruction can be mitigated. 
To obtain an understanding of the transport mechanisms, we investigate how \ce{Na+} and \ce{O^{2-}} diffuse through the screened coatings compositions in their amorphous state.
We calculate ionic diffusivity, flux, and transport time through the candidate coating materials using ML-MD simulations, driven by a machine-learning interatomic potential (MLIP), and Onsager transport models, following the methodology described in Section~\ref{sec:diffusion}. Further details on the applied methodology can be found in Sections~\ref{sec:mpmorph}-\ref{sec:si_diffusion_table} of the Supplementary Information.

We estimate the room-temperature self-diffusion coefficients of \ce{Na+} ($D^{Na}_{300K}$) and \ce{O^{2-}} ($D^{O}_{300K}$), extrapolated from high temperature values for $D^{Na}$ and $D^{O}$ respectively.
Because calculating ionic diffusivities for every promising coating candidate is computationally prohibitive, we select 15 representative compounds for detailed transport analysis. The selected materials span diverse cation chemistries, from main-group elements (Al, B, Ca, and Be) to transition metals (Fe, Cr, Ti, V, and Sc), as well as several anion classes: polyanionic oxides (e.g., \ce{AlPO4}, \ce{CaSO4}, \ce{NaNO3}), metal oxides (e.g., \ce{Al2O3}), and fluorides and chlorides (e.g., \ce{NaAlF4} and \ce{NaAlCl4}). These compounds sample the material categories defined in this work and include candidates near the chemical and electrochemical stability thresholds, allowing us to assess whether favorable transport can compensate for imperfect thermodynamic stability. We also include established coating or additive materials from the literature that do not pass the screening tiers or are not part of the screening, such as \ce{V2O5} and \ce{TiO2} (failing the electrochemical tier in the screening) and the borate \ce{Na3B11O18}, for comparison.\cite{gao2024ultrathin, hai2014gradient, zhang2020direct, chen2026interfacial, chen2025boron, cheng2022materials, dogan2025nmfotio2, liu2025natiox, ling2024nabo2, zhang2019lbo} We place particular emphasis on polyanionic oxides, since they are known to decouple working-ion and \ce{O^{2-}} diffusion in Li-ion coatings.\cite{cheng2022materials, xiao2019computational} 
\begin{figure}[h!]
    \centering
    \includegraphics[width=\linewidth]{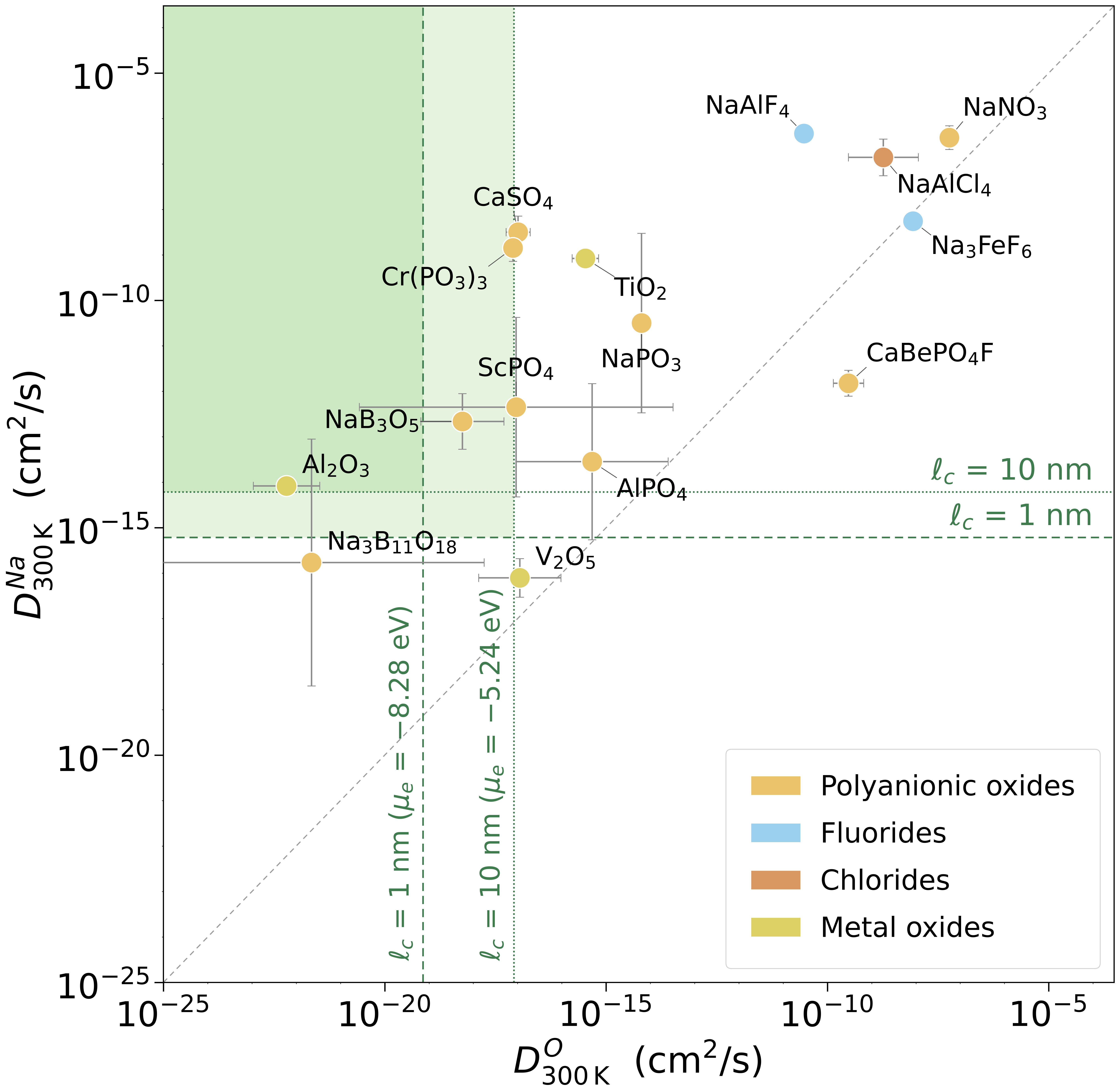}
    \caption{Calculated room-temperature self-diffusion coefficients of \ce{Na+}($D_{\text{300K}}^{Na}$) and \ce{O^{2-}} ($D_{\text{300K}}^{O}$) in selected compounds. The dashed lines represent the approximated $D_{\text{300K}}^{Na}$ and $D_{\text{300K}}^{O}$ on coating thicknesses between 1 and 10 nm.}
    \label{fig:D_NavsD_o}

\end{figure}
Fig.~\ref{fig:D_NavsD_o} illustrates the distribution of $D^{Na}_{300K}$ and $D^{O}_{300K}$ in the selected compounds. The activation energies $E_a$ and extrapolated $D_{300K}$ values of the 15 compounds, with their error bounds, are listed in Tables~\ref{tab:s1_na} and~\ref{tab:s2_o} (Section~\ref{sec:si_diffusion_table} of the Supplementary Information).

As observed previously for Li-ion amorphous coatings,\cite{cheng2022materials} we observe that the diffusion of \ce{Na+} and \ce{O^{2-}} is related, i.e., a composition exhibiting a high $D^{Na}_{300K}$ tends to also exhibit a high $D^{O}_{300K}$. It is also evident from the figure that, much like the trend shown for Li-ion coating materials, \ce{Na+} diffuses longer distances than \ce{O^{2-}} in the same amount of time for most compounds.\cite{cheng2020evaluation} We also find that, unsurprisingly, faster \ce{O^{2-}} diffusion is observed where the metal-O bonds in the oxide are weaker, in agreement with the (vibration-hop) transport mechanism identified for metal oxides in LIBs.\cite{cheng2020evaluation}

While fluoride materials exhibit excellent electrochemical and chemical stability together with low overpotentials, our calculations indicate that halide coatings are relatively transparent to \ce{O^{2-}} transport. Consequently, they may provide limited protection against oxygen loss from the cathode surface and the associated structural transformation toward a densified rocksalt or spinel phase.

For many systems, replacing a monatomic anion with a polyanion appears to stabilize the oxygen sublattice, thereby suppressing \ce{O^{2-}} mobility, while \ce{Na+} remains free to move. This trend is consistent with the chemical intuition that polyanions more effectively screen the mobile working ion from \ce{O^{2-}}, flattening the migration energy landscape for \ce{Na+} while strengthening and localizing oxygen within the polyanion framework.\cite{tian2020promises}

\begin{figure}[h!]
    \centering
    \includegraphics[width=0.85\textwidth]{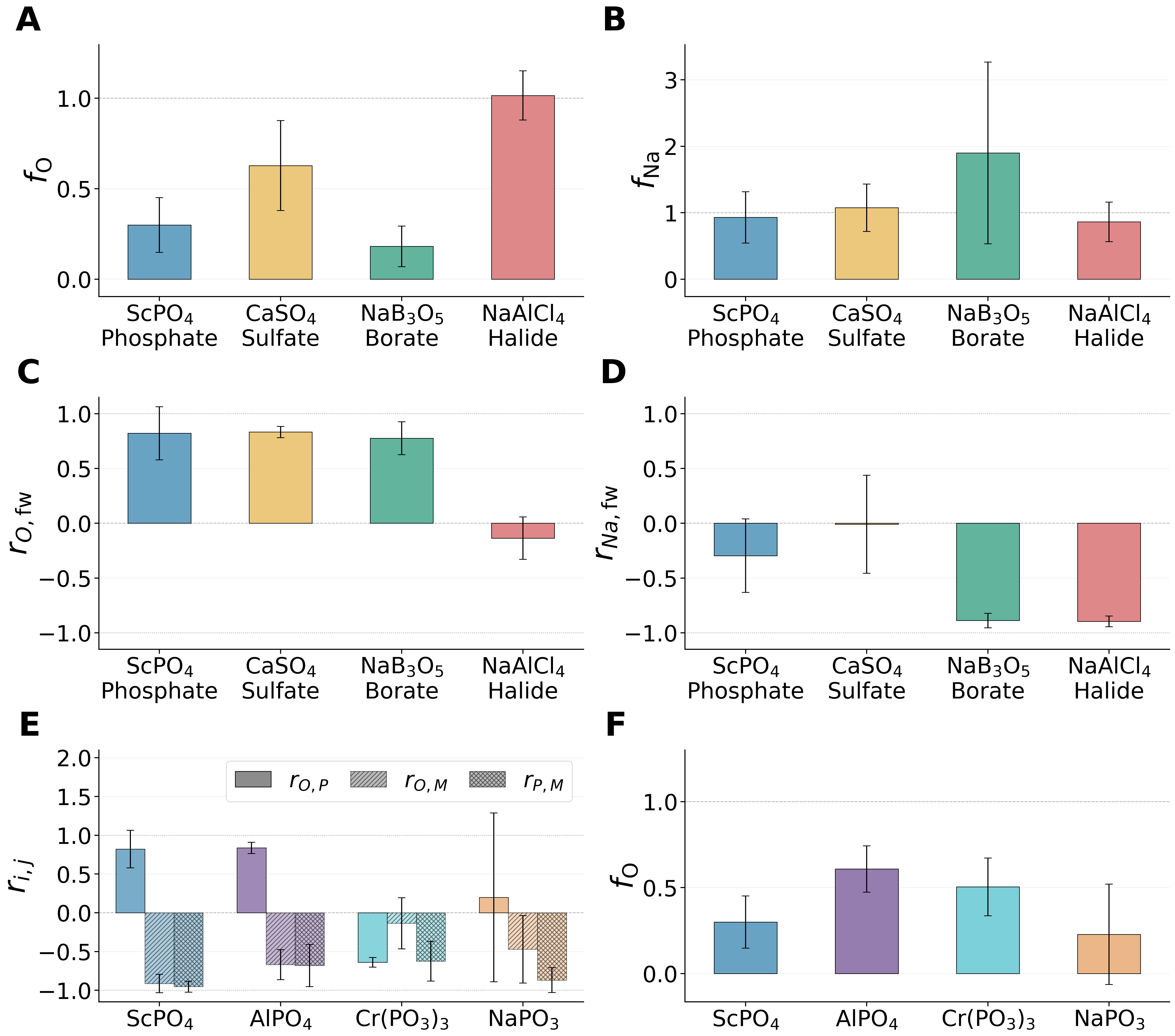}
    \caption{Analysis of the cross-ion correlations (A: $f_O$, B: $f_{Na}$, C: $r_{O, \text{fw}}$ and D: $r_{Na, \text{fw}}$) at 2500 K across various frameworks. Analysis of cross-ion terms (E: $r_{i,j}$ and F: $f_O$) between phosphates studied in this work. Refer to Eqs.~\eqref{eq:f_i} and \eqref{eq:r_ij} for definitions of $f_i$ and $r_{i,j}$.}
    \label{fig:cross_terms}
\end{figure}

Furthermore, ML-MD allows us to compute the full ionic transport tensor, providing insight into the atomistic transport mechanisms of Na and O (Fig.~\ref{fig:cross_terms}). To probe these mechanisms, we analyze the transport descriptors $f_i$ and $r_{i,j}$ (defined in Section~\ref{sec:diffusion}) at 2500 K, where the systems are melt-like and all species exhibit appreciable mobility. Consistent with chemical intuition, polyanionic oxides such as \ce{NaB3O5}, \ce{ScPO4}, and \ce{CaSO4} effectively constrain the \ce{O^{2-}} ions. This is reflected by $L_{OO}<L_{OO}^{\text{self}}$ (i.e., small $f_O$), indicating significant correlations in oxygen transport. Moreover, \(r_{O,\mathrm{fw}}>0\) indicates that \ce{O^{2-}} motion is positively correlated with that of the respective framework-forming species (B, P, and S), suggesting that oxygen remains associated with the polyanionic units during transport. In contrast, $L_{NaNa}$ is comparable to $L_{NaNa}^{\mathrm{self}}$, indicating that Na transport approaches the dilute limit and is only weakly affected by the mobility of other ions.
At the same time, $r_{Na,\mathrm{fw}}<0$ indicates that Na motion is anticorrelated with that of the framework units. Together, these results point to relatively decoupled \ce{Na+} transport while oxygen remains strongly coupled to the polyanionic framework.

In the halides, on the other hand, \ce{O^{2-}} is not coupled to the framework ($f_O \approx 1$, $r_{O,\mathrm{fw}} \approx 0$). Because \ce{O^{2-}} is a minority species rather than a framework anion, strong coupling to the framework ions is less likely. In \ce{NaAlCl4} for example, both $L_{NaNa}$ and $L_{OO}$ are comparable to their self counterparts, implying neither \ce{Na+} nor \ce{O^{2-}} are strongly affected by correlations to the other ions. We also note that the cross-correlation coefficients ($r_{Na, O}$) computed in our analysis indicate no direct correlation between \ce{Na+} and \ce{O^{2-}} diffusion on the time scale of our simulations.

Due to the large number of phosphates that survive the chemical stability screening, we also examine the mechanistic differences in transport between four selected phosphates (\ce{ScPO4}, \ce{AlPO4}, \ce{Cr(PO3)3} and \ce{NaPO3}), shown in Fig.~\ref{fig:cross_terms}. These phosphates span a wide range of \ce{O^{2-}} transport behavior governed by two coupled structural factors: the connectivity of the polyanion framework and the nature of the central metal cation. \ce{ScPO4} as a crystal adopts an orthophosphate structure, in which the \ce{Sc^3+} stabilizes isolated \ce{PO4} tetrahedra with no bridging O, and such coordination motifs survive into our melts. \ce{O^{2-}} therefore moves rigidly with the \ce{PO4} unit (large positive $r_{O,P}$) while being pinned by Sc ($r_{O,\text{Sc}}, r_{P,\text{Sc}} \neq 0$), strongly suppressing collective transport ($f_O \approx 0.3$). \ce{AlPO4} adopts a three-dimensional Al-O-P covalent network in which tetrahedral Al and P alternate, with every O bridging one Al and one P. Unlike \ce{ScPO4}, O is coordinated to both the Al and P sub-lattices simultaneously, which weakens but does not eliminate metal pinning ($r_{O,\text{Al}}, r_{P,\text{Al}} \neq 0$), while O continues to move with P ($r_{O,P} = 0.84$).  The metaphosphates \ce{Cr(PO3)3} and \ce{NaPO3} contain chains of corner-sharing phosphate tetrahedra, with roughly one-third of the oxygen atoms occupying bridging P-O-P sites. These linkages provide a structural basis for cooperative motion along the phosphate chains.  In \ce{Cr(PO3)3}, octahedral \ce{Cr^3+} is coordinated to terminal phosphate oxygen from the chains and, at a Cr:P ratio of 1:3, leaves the majority of oxygen of the polyhedral \ce{PO_x} units free of direct metal coordination ($r_{O,\text{Cr}} \to 0$). In \ce{NaPO3}, monovalent \ce{Na+} is itself mobile and bonds directly to chain O, introducing a $r_{O,\text{Na}} \neq 0$ that partially couples \ce{O^{2-}} motion to \ce{Na+} migration rather than to the cooperative chain mechanism. Taken together, these data suggest that in addition to favoring polyanionic frameworks, additional factors such as chain connectivity and the ability of the central metal cation to coordinate with \ce{O^{2-}} must also be taken into consideration when engineering amorphous coatings to effectively block \ce{O^{2-}} transport. 

It should also be noted that our diffusion analysis does not capture the kinetics of surface structural transformations or the back-diffusion of transition metals, both of which may contribute to surface reconstruction and the formation of a densified layer.

\subsection{Overpotential and diffusion time}\label{sec:overpot_diff_results}

Insufficient \ce{Na+} diffusivity through the coating can lead to increased interfacial resistance and generate larger overpotentials at high current densities, potentially causing rate-dependent capacity loss.\cite{li2014significant} We evaluate the 15 compounds in our diffusion dataset according to their ability to support \ce{Na+} transport while suppressing \ce{O^{2-}} transport, using the relationships defined in Section~\ref{sec:diffusion} and the central estimates of $D_{300K}$ (error bounds are listed in Tables~\ref{tab:s1_na} and~\ref{tab:s2_o}).  We use Eq.~\eqref{eq:final_eq} to estimate the coating-induced overpotential, \(\Delta V\), at the cathode surface and adopt \(\Delta V \leq 0.1\) V as the criterion for sufficiently rapid \ce{Na+} transport. Above this threshold, transport through the coating is considered significantly limiting.

\begin{figure}[h!]
    \centering
    \includegraphics[width=0.92\textwidth]{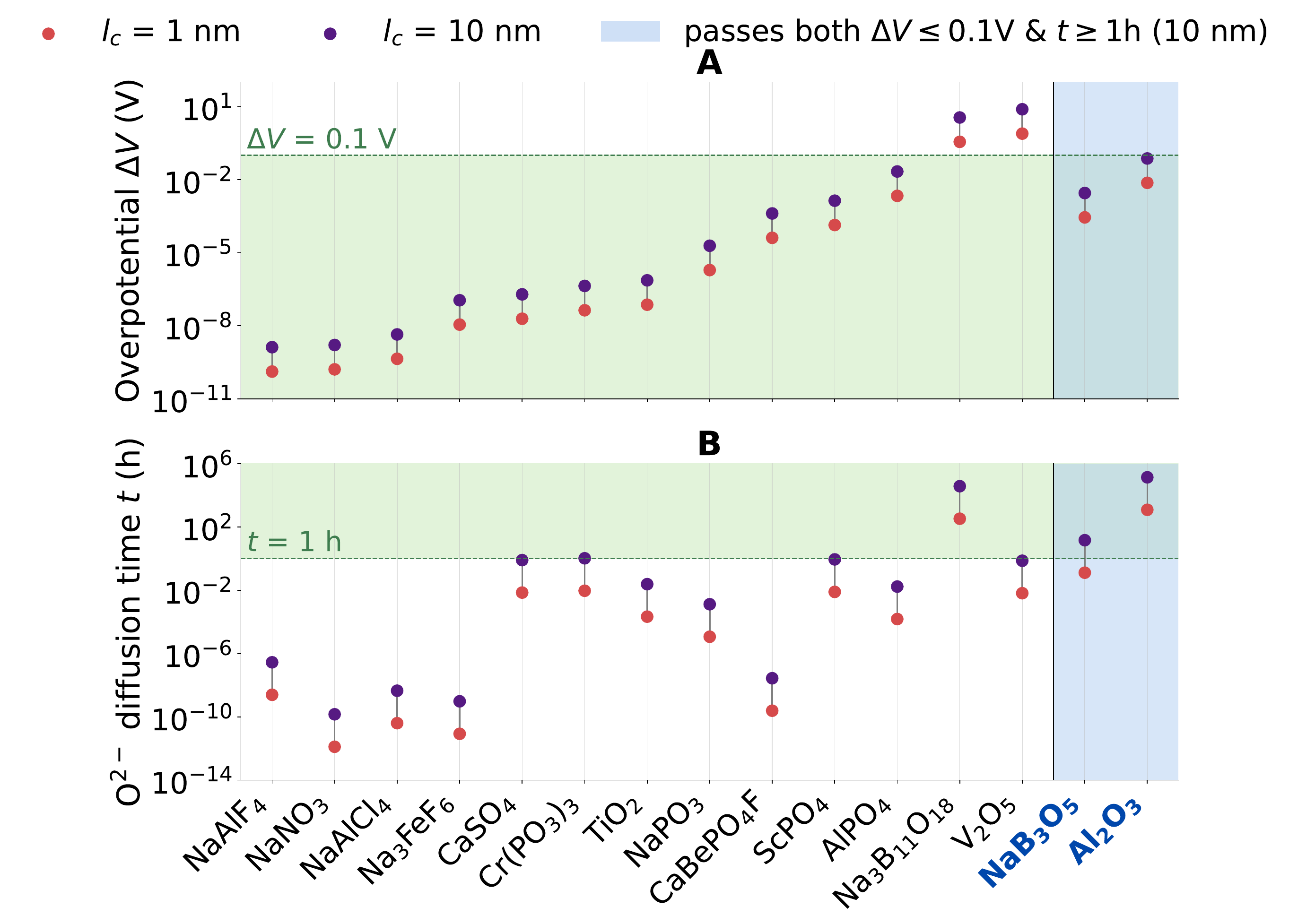}
    \caption{(A) Computed \ce{Na+} overpotential $\Delta V$ across the coating for $l_c$ = 1 nm (red) and $l_c$ = 10 nm (purple), for the 15 compounds selected for transport analysis, sorted in ascending order of $\Delta V$. The dashed line marks the $\Delta V = 0.1$ V criterion. (B) Corresponding \ce{O^{2-}} diffusion time $t$ through the coating, computed using the same \ce{NiO_2} densification framework described in Section~\ref{sec:flux_transport}, with $\mu^O_e = -8.28$ eV for $l_c$ = 1 nm and $\mu^O_e = -5.24$ eV for $l_c$ = 10 nm. The dashed line marks the $t$ = 1 h criterion. \ce{NaB_3O_5} and \ce{Al_2O_3} (right, highlighted) are the only compounds that satisfy both criteria simultaneously at $l_c$ = 10 nm for both oxygen-reservoir limits.}
    \label{fig:overpotential_diffusion}
\end{figure}

We take \ce{NaNiO2} as the reference cathode material, with density $\rho$ = 4.85 g cm$^{-3}$ and theoretical capacity $C$ = 235.8 mAh g$^{-1}$.\cite{han2014structural}
Assuming a particle radius $r$ = 1 $\mu$m and a 1C-rate current density through the coating, we calculate $\Delta V$ for 1 and 10 nm conformal coatings from $D^{Na}_{300K}$ and a representative \ce{Na+} concentration $c^{Na}$ = 10$^{22}$ cm$^{-3}$, applied uniformly across compounds. Since $\Delta V$ scales inversely with $c^{Na}$, compounds close to the threshold are sensitive to this choice (e.g., \ce{Al2O3} at $l_c$ = 10 nm, $\Delta V$ = 0.074 V).
At this concentration, the $\Delta V \leq 0.1$ V criterion corresponds to a minimum \ce{Na^+} diffusivity of $D^{Na}_{300K} \geq 6.11\times10^{-16}$ cm$^2$ s$^{-1}$ at $l_c$ = 1 nm and of $6.11\times10^{-15}$ cm$^2$ s$^{-1}$ at 10 nm, corresponding to the horizontal dashed lines in Fig.~\ref{fig:D_NavsD_o}.
$\Delta V$ values computed across a 1 and 10 nm conformal coating from $D^{Na}_{300K}$ are shown in Fig.~\ref{fig:overpotential_diffusion}A.
Fig.~\ref{fig:overpotential_diffusion}A shows that \ce{Na+} overpotentials span several orders of magnitude across the dataset. Thirteen of the 15 compounds, including \ce{NaB_3O_5} and \ce{Al_2O_3}, remain below the $\Delta V \leq 0.1$ V criterion at both coating thicknesses; fluorides and chlorides such as \ce{NaAlF_4} and \ce{NaNO_3} ($D^{Na}_{300K}$ = $4.66\times10^{-7}$ and $3.79\times10^{-7}$ cm$^2$ s$^{-1}$, respectively) show the lowest overpotentials. Two compounds, \ce{V_2O_5} and \ce{Na_3B_{11}O_{18}} ($D^{Na}_{300K} = 7.89\times10^{-17}$ and $1.72\times10^{-16}$ cm$^2$ s$^{-1}$, respectively), exceed the threshold at both 1 nm and 10 nm, which suggests that \ce{Na+} transport is the limiting factor in their application.

The effectiveness of a surface coating in retaining oxygen in the cathode is determined by both kinetic and thermodynamic factors, such as the oxygen diffusion rate in the coating materials and the oxygen chemical potential gradient across the coating layer.
To evaluate the effectiveness of these coatings in blocking \ce{O^{2-}} transport, we estimate
the time $t$ required for \ce{O^{2-}} to diffuse through the coating, using the framework developed by Cheng et al.\cite{cheng2022materials}
We consider \ce{NiO_2} as the reference cathode. The surface \ce{NiO_2} layer transforms into rocksalt \ce{NiO} or spinel \ce{Ni_3O_4}, both predicted byproducts of the degradation mechanism from the layered \ce{NiO_2}.\cite{lu2001situ, xu2014identifying, steele2026evolution, wang2017unravelling, cheng2022materials} Here we focus on spinel \ce{Ni_3O_4}, which corresponds to the loss of one third of the lattice oxygen (one half for \ce{NiO}) and therefore provides a relatively conservative estimate of oxygen retention. The high oxygen chemical potential of a charged cathode drives \ce{O^{2-}} diffusion from the cathode surface toward the electrolyte, where it is released as \ce{O_2} on the electrolyte-facing interface. The upper-bound number of \ce{O^{2-}} ions removed from the cathode surface is then $N = \frac{1}{3}V_s c^{O}_{max}$, where $c^{O}_{max}$ is the concentration of O atoms (\ce{O^{2-}} ions) in \ce{NiO2}, and $V_s$ and $S_c$ are, respectively, the shell volume and coated-particle surface area of the surface \ce{Ni3O4} layer.
The calculated \ce{O^{2-}} concentration in \ce{NiO_2} is $c^{O}_{max} = 5.14\times10^{22}$ cm$^{-3}$.

Combining Eqs.~\eqref{eq:self_diffusion} and~\eqref{eq:t_equation2}, we derive the Onsager coefficient $L_{OO}$ from the room-temperature \ce{O^{2-}} self-diffusion coefficient $D^{O}_{300K}$, and we express the diffusion time $t$ as: 

\begin{equation}\label{eq:appl_eq_2}
    t = \frac{\frac{1}{3}[r^3-(r-l_s)^3]}{3(r+l_c)^2}\frac{c^{O}_{max}l_c}{L_{OO}(\mu^O_c - \mu^O_e)}   = \frac{[r^3-(r-l_s)^3]}{9(r+l_c)^2}\frac{c^{O}_{max}l_c}{L_{OO}(\mu^O_c - \mu^O_e)}
\end{equation}

As noted in Section~\ref{sec:flux_transport}, since $r \gg l_s, l_c$, the first term in Eq.~\eqref{eq:appl_eq_2} is effectively constant for a given $r$, so the time $t$ required to transport a given amount of \ce{O^{2-}} through the coating is governed mainly by the Onsager coefficient $L_{OO}$, which is dependent on the chemical composition of the coating, on the coating thickness $l_c$ and the oxygen chemical potential difference $\mu^O_c - \mu^O_e$ across the coating. We therefore estimate $t$ over a range of $l_c$ and $\mu^O_e$ values.\cite{cheng2022materials} The oxygen chemical potential on the cathode side ($\mu^O_c$) is estimated from the cathode densification reaction, consistent with the phase diagram: layered \ce{NiO2} densifies to spinel \ce{Ni3O4}, releasing oxygen at $\mu^O_c = -4.95$ eV.

By contrast, the oxygen chemical potential at the electrolyte-facing interface, $\mu^O_e$, is set by the thermodynamic reservoir that drives oxygen transport through the coating. We bracket this boundary condition using two limiting phase equilibria: (i) a lower bound, $\mu^O_e=-8.28$ eV, defined by equilibrium between \ce{Na3PS4} and the reaction products \ce{Na3PS3O}, \ce{Na2S5}, and \ce{NaPO3}; and (ii) an upper bound, $\mu^O_e=-5.24$ eV, corresponding to equilibrium with \ce{O2} gas at room temperature and $P_e^{O2}=0.21$ atm, for which $\mu^O_e=\frac{1}{2}\mu_{\ce{O2}}(T,P_e^{O2})$.\cite{cheng2022materials} We therefore consider the range $-8.28 \leq \mu^O_e \leq -5.24$ eV.

Eq.~\eqref{eq:t_equation2} shows that, for a given coating and primary particle size, a longer \ce{O^{2-}} diffusion time $t$ is inversely proportional to the oxygen chemical potential gradient. We therefore estimate the \ce{O^{2-}} diffusion time by varying $l_c$ and $\mu^O_e$: $l_c$ = 10 nm, $\mu^O_e$ = -5.24 eV corresponds to the slowest \ce{O^{2-}} diffusion, while $l_c$ = 1 nm, $\mu^O_e$ = -8.28 eV to the fastest. Following Cheng et al.,\cite{cheng2022materials} we assume an $r$ = 1 $\mu$m \ce{NaNiO_2} primary particle and an $l_s$ = 2 nm surface \ce{Ni_3O_4} layer. We also set the upper limit of \ce{O^{2-}} diffusivity at t $\geq$ 1 h, so that not all \ce{O^{2-}} ions that are evolved from surface \ce{NiO_2} layer diffuse through the coating under 1C-rate.
Since $\mu^O_c$ is evaluated at the fully charged state, where the driving force for \ce{O^{2-}} loss is highest, this estimate is best interpreted as a retention time near peak state of charge rather than an average over a complete cycle.

Using the same particle configuration and assuming an \ce{O^{2-}} concentration $c^O = 10^{22}$ cm$^{-3}$ in the coating layer, we find the strictest limit $D^{O}_{300K} = 7.32\times10^{-20}$ cm$^2$ s$^{-1}$ for $l_c$ = 1 nm, $\mu^O_e = -8.28$ eV, and the least strict $D^{O}_{300K} = 8.25\times10^{-18}$ cm$^2$ s$^{-1}$ for $l_c$ = 10 nm, $\mu^O_e = -5.24$ eV,
shown as the vertical dashed lines in Fig.~\ref{fig:D_NavsD_o}.

Fig.~\ref{fig:overpotential_diffusion}B shows the corresponding characteristic \ce{O^{2-}} diffusion times across the coating, calculated using Eq.~\eqref{eq:appl_eq_2}. The estimated diffusion times span a wide range across the dataset. Materials such as \ce{NaAlF4}, \ce{NaNO3}, and \ce{NaAlCl4} allow oxygen to diffuse across the coating in well under an hour at both thicknesses considered, consistent with their high \ce{O^{2-}} diffusivities ($D^{O}_{300K} > 10^{-11}$ cm$^2$ s$^{-1}$). In contrast, \ce{NaB3O5}, \ce{Na3B11O18}, and \ce{Al2O3} exhibit estimated \ce{O^{2-}} diffusion times exceeding 1 h for a coating thickness of $l_c=10$ nm, while \ce{Cr(PO3)3} lies just above the threshold ($t\approx1.0$ h).

Since the green region in Fig.~\ref{fig:D_NavsD_o} represents the favorable \ce{Na+} and \ce{O^{2-}} diffusivity window, a compound falling on the top left area will be more desirable in terms of facilitating \ce{Na+} transport while blocking \ce{O^{2-}} transport. 
Only two compounds satisfy both criteria simultaneously ($\Delta V \leq$ 0.1 V and $t \geq$ 1 h) at coating thickness $l_c$ = 10 nm, for both oxygen-reservoir limits considered: \ce{NaB_3O_5} and \ce{Al_2O_3}. In particular, \ce{Al_2O_3} satisfies the retention criterion for all four combinations of thickness and oxygen reservoir considered, whereas \ce{NaB_3O_5} does so for three of the four, failing only for $l_c$ = 1 nm with $\mu^O_e$ = -8.28 eV ($t$ = 0.13 h).
Both candidates are predicted to combine sufficient \ce{Na+} mobility with strongly suppressed \ce{O^{2-}} transport ($D^{Na}_{300K} = 2.17\times10^{-13}$ cm$^2$ s$^{-1}$, $D^O_{300K} = 5.70\times10^{-19}$ cm$^2$ s$^{-1}$ for \ce{NaB_3O_5}, $D^{Na}_{300K} = 8.26\times10^{-15}$ cm$^2$ s$^{-1}$, $D^O_{300K} = 6.04\times10^{-23}$ cm$^2$ s$^{-1}$ for \ce{Al2O3}), making them the most promising coating candidates identified in this screening work. Literature evidence highlights the protective role displayed by \ce{Al2O3} coatings at Na-ion layered oxide interfaces, with a clear improvement in the cyclic stability of the battery.\cite{hwang2017resolving, kaliyappan2017enhanced} 

Motivated by Cheng et al.'s observation that, for a fixed densified surface layer, cathode choice (\ce{LiNiO2}, \ce{LiCoO2}, \ce{LiMn2O4}) has only a marginal effect on the computed $\Delta V$ and $t$ (Fig.~S4 of Ref.~\citenum{cheng2022materials}), we assume a similar behavior for the spinel surface layer and the analogous Na-ion cathodes considered here and employ the same \ce{Na+} and \ce{O^{2-}} diffusivity window across all cathodes in this work.
It should be noted that these diffusion times are estimated from self-diffusion coefficients, i.e., they assume $L_{OO} \approx L_{OO}^{\text{self}}$, and that $L_{OO}$ and the chemical potential gradient are constant across the coating.
They are therefore approximate tracer-diffusion descriptors rather than rigorous bounds: cross-ion correlations can suppress ($f_O<1$) or enhance ($f_O>1$) oxygen transport relative to this estimate. For the polyanionic candidates analyzed here, $f_O<1$ at 2500 K (Fig.~\ref{fig:cross_terms}), suggesting that the self-diffusion estimate is conservative, although these correlations could not be extrapolated to room temperature.

\subsection{Design Rules and Conclusions}
Cathode coatings represent an effective engineering solution to suppress high-voltage degradation in Na-ion cathodes, but their rational design has so far heavily relied on the insights available from Li-ion literature. In this work, we apply a high-throughput computational screening pipeline, paired with ML-MD, to identify amorphous coating chemistries that combine high \ce{Na^+} diffusivity with effective \ce{O^{2-}} blocking, testing the transferability of the Li-ion coating design principles to the Na-ion case.

A total of 200,487 candidate materials in the Materials Project were screened for thermodynamic stability, electronic insulation, electrochemical stability against Na/\ce{Na+}, and chemical compatibility with representative Na-ion cathode and electrolyte compositions, narrowing the pool to 442 compounds. We selected 15 representative materials from our screened database and the broader literature, with an emphasis on polyanionic oxides, and performed a detailed ionic transport analysis using ML-MD and Onsager transport models.

Two of the 15 compounds selected for transport analysis, \ce{NaB_3O_5} and \ce{Al_2O_3}, satisfy both the \ce{Na+}-overpotential ($\Delta V \leq$ 0.1 V) and \ce{O^{2-}}-retention ($t \geq$ 1 h) criteria simultaneously at a coating thickness of 10 nm (for both oxygen-reservoir limits considered, as shown in Section~\ref{sec:overpot_diff_results}). However, it is noteworthy that neither \ce{Al_2O_3} nor \ce{NaB_3O_5} meets the electrochemical stability thresholds ($V_{red} \leq$ 2.5 V, $|V_{ox}| \geq$ 4 V), as both fall short of the $|V_{ox}| \geq$ 4 V cutoff. This result highlights a trade-off between chemical and electrochemical stability and the ability to support \ce{Na+} transport while suppressing oxygen diffusion. Coating selection should therefore prioritize the properties that address the dominant degradation mechanism under the intended operating conditions.

\ce{Al_2O_3}'s protective effect at Na-cathode interfaces has been reported across a broad range of O3- and P2-type layered oxide chemistries and synthetic protocols.\cite{hwang2017resolving,kaliyappan2017enhanced,zhang2024enhanced,chang2022enhancing,liu2016layered}
For instance, dry-ball-milled nanoparticle \ce{Al2O3} coatings are known to suppress HF-driven interfacial degradation on an O3-type Na(Ni,Co,Mn)O$_2$ cathode, improving both half-cell cycling (91\% vs.\ 80\% capacity retention after 50 cycles at 0.5C) and full-cell cycling (75\% retention after 300 cycles), improving significantly from the failure at cycle 160 displayed by the bare cathode.\cite{hwang2017resolving} Similarly, an approximately 0.3~nm-thick \ce{Al2O3} coating deposited by ALD was reported to stabilize a P2-type Na(Ni,Co,Mn)O\(_2\) cathode,\cite{kaliyappan2017enhanced} and wet-chemistry \ce{Al_2O_3} coatings show an improvement on the performance and cyclability of O3- and P2-type Na(Ni,Fe,Mn)O$_2$ oxides, raising capacity retention to 81\% after 100 cycles at 1C (almost 80\% in a full cell after 500 cycles)\cite{zhang2024enhanced} and stabilizing the cathode surface after 30 days of air exposure.\cite{chang2022enhancing} While these studies mainly point to HF scavenging as the origin of the improvement, our results highlight the suppression of \ce{O^{2-}} transport through \ce{Al2O3} as an added reason for its protective effect. On the other hand, no synthesis or electrochemical cycling data for a \ce{NaB_3O_5}-coated cell has been reported to date. This material has been identified as a promising candidate in similar high-throughput computational screenings, highlighting its interfacial chemical and thermodynamic stability and its ability to suppress interfacial decomposition between halide solid electrolytes and high-voltage Na cathodes.\cite{jang2026interfacial} 

Our screening and transport analyses suggest several general design principles for Na-ion cathode coatings. An effective coating should combine high oxidative stability and low oxygen permeability with complete, conformal coverage of the cathode surface. First, these requirements favor amorphous coatings deposited using conformal techniques such as ALD.\cite{aykol2018oxidation, zhang2013structural, zhao2012ultrathin} Second, coating thickness must balance the competing requirements of rapid \ce{Na+} transport and effective oxygen retention. Increasing the thickness suppresses oxygen loss but also impedes \ce{Na+} diffusion, potentially reducing rate capability.\cite{jung2009enhanced, chang2010effects, li2013atomic, myung2007functionality} Combining the criteria introduced in Section~\ref{sec:overpot_diff_results}, the most permissive limits ($l_c=1$ nm, $\mu^O_e=-8.28$ eV) are $D^{Na}_{300K}\geq6.11\times10^{-16}$ and $D^{O}_{300K}\leq7.32\times10^{-20}$ cm$^2$ s$^{-1}$, and the least permissive ($l_c=10$ nm, $\mu^O_e=-5.24$ eV) are $D^{Na}_{300K}\geq6.11\times10^{-15}$ and $D^{O}_{300K}\leq8.25\times10^{-18}$ cm$^2$ s$^{-1}$; at a fixed reservoir, the $D^O$ limit scales roughly linearly with $l_c$. Because $t$ scales linearly with $l_c$ [Eq.~\eqref{eq:t_equation2}], thickness provides a means of balancing the transport requirements. For marginal cases such as \ce{CaSO4}, \ce{ScPO4} and \ce{Cr(PO3)3}, which all satisfy the \ce{Na+} transport criterion, the oxygen-retention times at $l_c=10$ nm and $\mu^O_e=-5.24$ eV lie close to the 1 h target, within uncertainty ($t\approx0.80$, 0.89 and 1.0 h, respectively), with only \ce{Cr(PO3)3} passing, by a small margin. A modest increase in thickness beyond 10 nm may therefore allow all three to meet the $t\geq1$ h retention target while maintaining adequate \ce{Na+} transport. Indeed, with \ce{NiO} rather than \ce{Ni3O4} as the surface phase ($n = 1/2$ instead of $1/3$), all three would satisfy the criterion at 10 nm ($t \approx 1.2$, 1.3 and 1.6 h, respectively).

Third, coating composition should be chosen with the framework chemistry in mind, since decoupling \ce{Na^+} from \ce{O^{2-}} transport is the key objective in the rational design of these coatings. Our cross-correlation analysis (Section~\ref{sec:ion_diff}) shows that in polyanionic oxides such as \ce{NaB_3O_5}, \ce{ScPO_4}, and \ce{CaSO_4}, \ce{O^{2-}} is kinetically bound to the polyanion framework ($L_{OO} < L_{OO}^{\text{self}}$, $r_{O,\text{fw}} > 0$), while \ce{Na+} moves independently of, and even anti-correlated with the framework ($r_{Na,\text{fw}} < 0$), making polyanionic oxides the most promising coating family identified in this screen.
Halides such as \ce{NaAlCl4}, on the other hand, do not display this behavior: \ce{O^{2-}} is not coupled to the framework, so \ce{Na+} and \ce{O^{2-}} both remain mobile, resulting in \ce{O^{2-}} transparency, in agreement with results reported for this chemistry in Li-halide coatings.\cite{cheng2022materials, xiao2020understanding} However, their high interfacial stability suggests that halides may still be effective as electrolyte-facing layers in bilayer architectures, where they can mitigate electrolyte-cathode reactivity, or as standalone coatings for cathodes that do not release \ce{O2} during charge and therefore do not require an oxygen-blocking layer.\cite{jang2026interfacial}

This asymmetry mirrors the pattern previously reported for Li-ion coatings:\cite{cheng2022materials, xiao2019computational} oxides host strongly coupled \ce{Li+}-\ce{O^{2-}} motion with low \ce{O^{2-}} diffusion, fluorides and chlorides show relatively high \ce{O^{2-}} diffusivity regardless of \ce{Li+} conductivity, and polyanionic oxides combine high \ce{Li+} conductivity with decoupled \ce{Li+}-\ce{O^{2-}} motion, due to strong covalent bonding between oxygen and the nonmetal cation in the polyanion. 
Na content in the candidates is another condition to factor in the choice of the coating material. In analogy with ``Li-stuffed'' solid electrolytes, a higher Na atomic fraction in the same framework composition flattens the electrostatic landscape and improves ionic conductivity.\cite{thangadurai2014garnet, samson2019bird} In a previous screening of coating materials for LIBs, Cheng et al. described a similar trend for higher Li contents in the candidates, pointing out that a higher Li content improves conductivity but might narrow the electrochemical stability window of the material, in particular against oxidative decomposition.\cite{cheng2022materials} While we do not report an analogous Na-content-dependent trend in the decomposition limits of our screened compounds, these considerations suggest that the Na concentration in amorphous structures might play a fundamental role in engineering cathode coating materials with optimal performance. 

Beyond the two candidates highlighted here, several other chemistries that were identified as promising coatings in our screening have also been proposed independently by other groups. We note that these literature examples are characterized as crystalline or long-range ordered phases, whereas our own screen and diffusion analysis are carried out on amorphous structures, making the transport mechanisms not directly comparable even in the case of overlapping compositions. Moreover, none of these studies directly evaluate \ce{Na+}/\ce{O^{2-}} transport, assessing instead thermodynamic stability\cite{yu2019thermodynamic} or interfacial passivation (e.g., suppressing HF/\ce{H2O} attack or electrolyte side reactions).\cite{jo2018sodium, zhang2020alpo4, wang2019improved, zhang2019surface}
In a parallel high-throughput thermodynamic screening against sulfide solid electrolytes, \ce{Na3PO4} and \ce{NaAlO2} were identified as promising candidates for the anode/solid electrolyte (SE) interface, owing to their predicted stability against reductive decomposition near the Na-metal anode, while \ce{NaPO3} and the borate \ce{Na2B8O13} were identified for the cathode/SE interface (the latter exhibiting oxidative stability exceeding 4 V).\cite{yu2019thermodynamic} \ce{NaPO3} and \ce{AlPO4} have already been tested experimentally on distinct Na-cathode chemistries (e.g. P2- and P3-type Na(Ni,Mn)O$_2$, O3-type Na(Ni,Cu,Mg)O$_2$) improving capacity retention by up to 30\%: for instance, a 5 wt\% \ce{AlPO4} coating on P2-\ce{Na_{0.7}MnO_{2.05}} raises retention from 62.4\% to 92.4\% after 100 cycles at 1C.\cite{jo2018sodium, zhang2020alpo4, wang2019improved, zhang2019surface}

Overall, this work shows that several coating design rules established for Li-ion cathodes, such as the role of polyanionic frameworks in decoupling working-ion and oxygen transport and the trade-off between \ce{Na+} diffusion and oxygen retention at different coating thicknesses, can be transferred to the Na-ion case.
In particular, the cross coefficient analysis provides a helpful methodological tool to analyze the diffusion behavior of the candidate materials, as it takes a step beyond self-diffusion coefficients: Onsager cross-terms ($f_i$, $r_{i,j}$) can shed light on \ce{Na+} and \ce{O^{2-}} correlation, rather than inferring it only from the aggregate diffusion.\cite{karan2026ion}
We expect the screening and transport-analysis framework developed in this work to be directly applicable to other Na-ion cathode chemistries and to guide the search for new coating candidates beyond the two identified in this study.

\section*{Acknowledgements}

This work was supported by the Energy Storage Research Alliance ``ESRA'' (DE-AC02-06CH11357), an Energy Innovation Hub funded by the U.S. Department of Energy, Office of Science, Basic Energy Sciences. Data and workflow algorithms were provided and further developed with the aid of the Materials Project, which is funded by the U.S. Department of Energy, Office of Science, Office of Basic Energy Sciences, Materials Sciences and Engineering Division, under Contract No. DE-AC02-05CH11231: Materials Project Program KC23MP. Our research used resources of the National Energy Research Scientific Computing Center (NERSC), a Department of Energy Office of Science User Facility using NERSC award DOE-ERCAP0026371.
Claude (Anthropic) and ChatGPT (OpenAI) were used to assist with proofreading, consistency checks and language editing of the manuscript.

\section*{Author contributions}

The manuscript was written through contributions of all authors.
R.P.: conceptualization; methodology, investigation and formal analysis (screening, stability, overpotential, oxygen retention analysis); visualization; original draft.
V.K.: methodology, investigation and formal analysis (ion diffusion and Onsager transport-coefficient analysis); MLIP fine-tuning; visualization; original draft (diffusion section).
B.L.: MLIP fine-tuning.
K.A.P.: conceptualization, supervision, funding, review and editing. All authors approved the final version of the manuscript.

\section*{Conflicts of interest}

There are no conflicts to declare.

\section*{Data availability}

Data for this article, including the electrochemical stability limits and the reaction energies against cathodes and electrolytes for the 14,951 screened compounds, are available at MPContribs at \url{https://next-gen.materialsproject.org/contribs/projects/na_coatings_2026}, and have also been included as part of the Supplementary Information as a single CSV file (\path{na_coatings_full_database.csv}). The diffusion data for this article are available at Figshare at \url{https://doi.org/10.6084/m9.figshare.35281084}.

\bibliographystyle{refstyle}
\bibliography{references}

\clearpage

\setcounter{section}{0}
\setcounter{table}{0}
\setcounter{figure}{0}
\setcounter{equation}{0}
\setcounter{page}{1}
\renewcommand{\thepage}{S\arabic{page}}
\renewcommand{\thesection}{S\arabic{section}}
\renewcommand{\theequation}{S\arabic{equation}}
\renewcommand{\thetable}{S\arabic{table}}
\renewcommand{\thefigure}{S\arabic{figure}}

\section*{Supporting Information: \\
\Large Stability and selective ion transport in amorphous cathode coatings for Na-ion batteries}

\section{Theoretical background and methodology}\label{sec:si_methods}
A detailed description of the methodology applied in all tiers of the screening protocol is provided here.

\subsection{Tiers 1-3: Thermodynamics}\label{sec:si_thermo}

\subsubsection{Electrochemical stability}\label{sec:si_electrochem}
The calculations of the electrochemical stability window follow the methodology proposed by Aykol et al.,\cite{aykol2016high} which combines DFT formation energies in the Materials Project and experimental thermochemical data for gaseous species.
As mentioned in Section \ref{sec:electrochem}, the Gibbs free energies of reaction $\Delta G^0$ of the reduction and oxidation reactions are expressed as:

\begin{equation}
    \Delta G^0 = H_{products} - H_{reactants}   -T(S_{gaseous~products} - S_{gaseous~reactants})
\label{eq:si_deltaG_approx}
\end{equation}

where H, T and S respectively represent the enthalpies, temperature and entropies. For solid phases, we assume P$\Delta$V contributions are negligible and H can be approximated with the DFT calculated internal energy E at 0 K. For the gaseous species, their entropy values S at room temperature are taken from the JANAF tables.\cite{chase1982janaf}
At room temperature, we assume the entropy contributions of solid phases are negligible while the entropy contributions of gaseous species (\ce{O2}, \ce{F2}, \ce{Cl2}, \ce{H2} and \ce{N2}) are much higher than that of solid phases.
For the oxidation limit we assume a one-step single ion dissolution: $A = A^{n+} + ne^-$. We then add the standard free energy of formation of a solvated ion, $\Delta G^0_{A^{n+}}$, to $\Delta G^0$ in Eq.~\eqref{eq:si_deltaG_approx}.
$\Delta G^0_{A^{n+}}$ can be calculated as -nFE$^0_{A^{n+}}$, where n is the valence state of the ion, F is Faraday's constant, and E$^0_{A^{n+}}$ is the standard oxidation potential of the $A^{n+}$ ion taken from the IUPAC publication.\cite{bard2017standard} Finally, the reaction potential (versus Na metal), V, can be obtained using $\Delta G = -zFV$:

\begin{equation}
    V = -\frac{\Delta G}{zF}
\label{eq:nernst}
\end{equation}

where $z$ is the number of electrons transferred in the reaction. More details on the applied methodology are reported in the Supplementary Information of Ref.~\citenum{cheng2022materials}.

\subsection{Category composition through the chemical stability screen}\label{sec:si_compositionvschem}

\begin{figure}[h!]
    \centering
    \includegraphics[width=\textwidth]{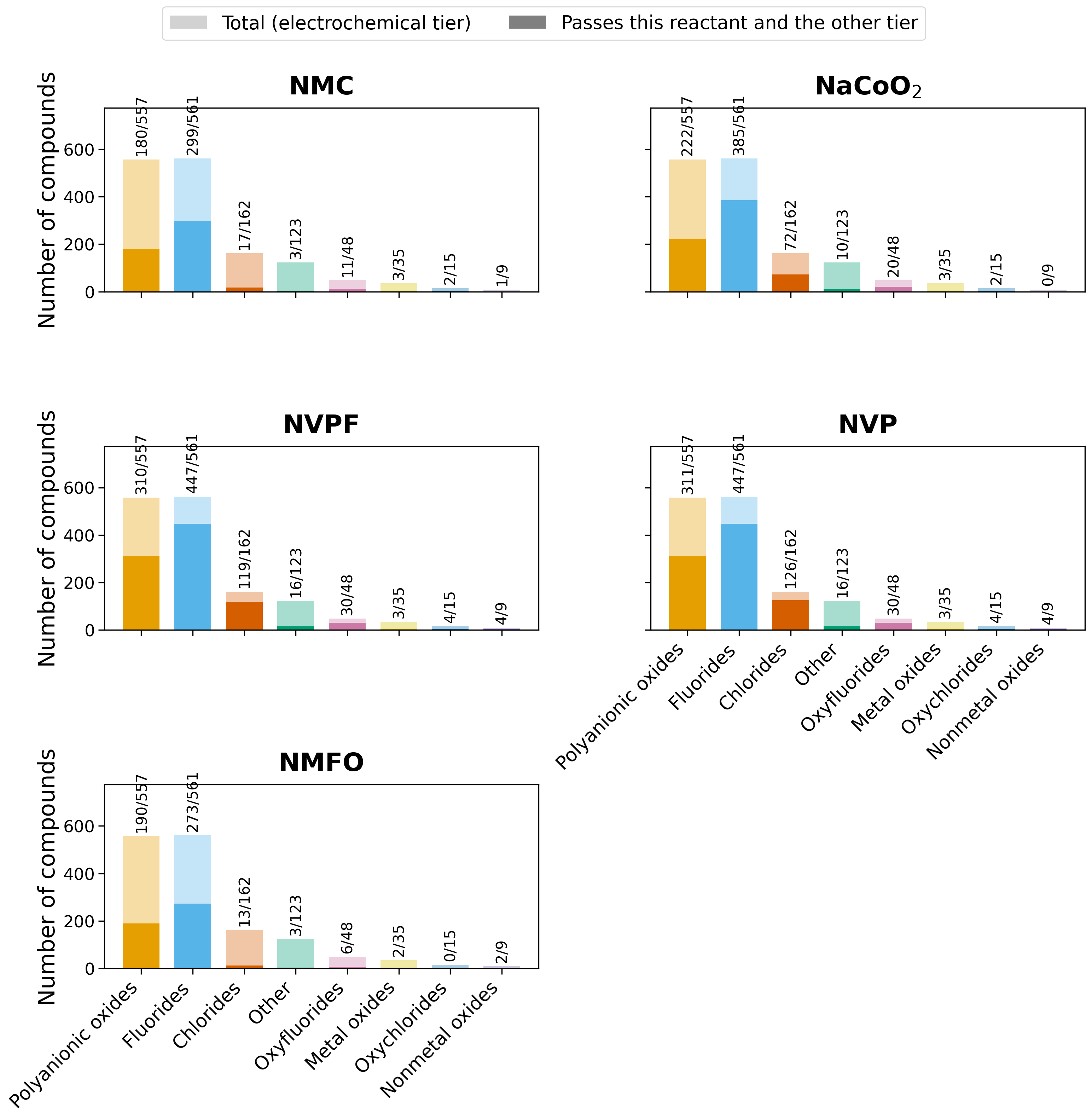}
    \caption{Number of compounds in each category passing the chemical-stability threshold ($\Delta E_{rxt} \geq -0.1$ eV/atom) against each of the five candidate cathodes (NMC, \ce{NaCoO2}, NVPF, NVP, NMFO) and the electrolyte screening, out of the electrochemical-stability tier.}
    \label{fig:si_cathode_category}
\end{figure}

\begin{figure}[h!]
    \centering
    \includegraphics[width=\textwidth]{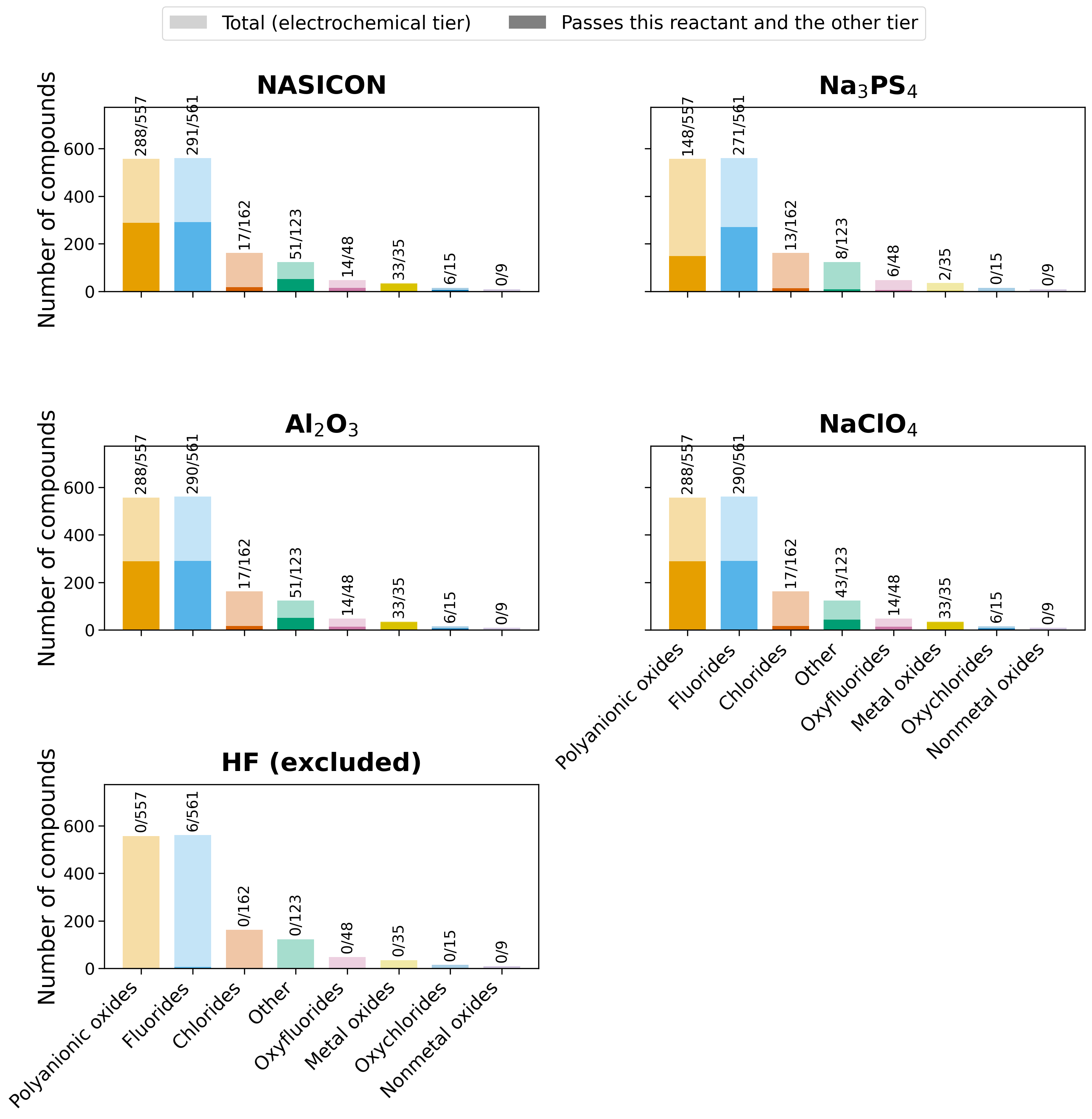}
    \caption{Number of compounds in each category passing the chemical-stability threshold ($\Delta E_{rxt} \geq -0.1$ eV/atom) against each of the five candidate electrolytes (\ce{NaClO4}, \ce{Na3PS4}, NASICON, \ce{Al2O3}, and HF; HF is shown for reference only and is excluded from the pass criterion) and the cathode screening, out of the electrochemical-stability tier.}
    \label{fig:si_electrolyte_category}
\end{figure}

Figs.~\ref{fig:si_cathode_category} and~\ref{fig:si_electrolyte_category} show, for each cathode and each electrolyte considered in the chemical stability screen (Section~\ref{sec:chem_results}), the number of compounds in each category that pass the reactant-specific reaction-energy threshold ($\Delta E_{rxt} \geq -0.1$ eV/atom), out of the 1,510 compounds in the electrochemical-stability tier. In all panels, the light bar gives the category total in the electrochemical-stability tier, and the dark bar the number that pass the threshold against that reactant and the other tier.

\section{Diffusion analysis workflow}\label{sec:si_diffusion_workflow}

To perform the kinetic analysis of the down-sampled candidate compositions, we leveraged recent advances in the field of foundational machine-learning interatomic potentials (MLIPs), in addition to well-benchmarked workflows in the Materials Project ecosystem to generate amorphous structures through \textit{ab initio} molecular dynamics. We provide a description of each component of this effort below.

\subsection{MPMorph workflow to generate amorphous configurations}\label{sec:mpmorph}

We use the MPMorph workflow\cite{aykol2018thermodynamic, zheng2024ab} to generate representative amorphous configurations at the specified temperatures in this study. This workflow relies on a series of short NVT molecular dynamics (MD) simulations guided by an equation of state (EOS) fit to find the equilibrium volume of the structure, and can be applied with either \textit{ab initio} MD or ML-MD. This workflow has been implemented in the \texttt{atomate2} Python package,\cite{ganose2025atomate2} and proceeds as follows:
\begin{itemize}
    \item Initial ``guess'' structures are generated using \texttt{packmol}\cite{martinez2009packmol} to randomly pack polyhedral units derived from Materials Project crystal structures corresponding to the target compositions in a cubic box with 100 atoms for \textit{ab initio} MD and 1000 atoms for ML-MD. The cell dimensions are estimated from composition-dependent atomic volumes derived from Materials Project structures.\cite{aykol2018thermodynamic}
    \item Starting from this initial structure, we perform uniform volumetric deformations of 0.8x, 1x and 1.2x; and run a 4 ps NVT MD simulation at the target temperature on each deformed structure until the external pressure and energy converge.
    \item A Birch-Murnaghan EOS is fit to the obtained pressure-volume and energy-volume data, and the cell volume is rescaled to the minimum. If the predicted equilibrium volume is outside the range explored, an additional 4 ps NVT MD is performed and the EOS is refit.
    \item The cell volume is then iteratively refit guided by the pressure-volume EOS fit using more 4 ps NVT MD simulations. This is performed for at most 20 tries or until the averaged external pressure is within 5 kbar of the target pressure (0 bar) in a 2 ps duration.
    \item Once the system is equilibrated, a 10 ps NVT MD is performed, from which structures are drawn every 3.3 ps to use for downstream analysis.
\end{itemize}

\subsection{Interatomic potential development}\label{sec:si_mlip}

We use the recently trained message passing with atomic cluster expansion (MACE) potential on the MP-ALOE dataset as the starting point for this study.\cite{mp-aloe} This specific variant was chosen to prefer the inclusion of DFT data at the r$^2$SCAN level of theory, which provides a better description of polarizable bonding environments present in some phases encountered in this work.\cite{mpr2scan_benchmark, r2scan_glasses_polarizable}

To generate data to fine-tune this potential, we run the MPMorph workflow on all compositions of interest in this study using VASP \textit{ab initio} MD at a target temperature of 3000 K. We further make use of the active learning framework implemented in VASP,\cite{vasp_mlmd_1, vasp_mlmd_2, vasp_mlmd_3} which trains a surrogate MLIP during the NVT AIMD simulation, using the MLIP to propagate the trajectory and falling back on an \textit{ab initio} step if the encountered configuration is sufficiently different from those the MLIP is trained on. This approach allows for $\approx$5x  speedup while retaining \textit{ab initio} accuracy on the obtained energy, forces and stresses. We sample the first and last frame from all obtained AIMD trajectories, including the trajectories used for computing the equation of state fits, resulting in a dataset of 4,404 structures. Here, we use AIMD to sample the representative configurations to avoid biasing the fine-tuning dataset to spurious artifacts learned by the base foundation model. We then recompute the energies, forces and stress of the sampled structures through single-point DFT calculations at both the GGA-PBE and r$^2$SCAN level of theory with settings consistent with the MatPES and MP-ALOE datasets\cite{kaplan2025foundationalpotentialenergysurface} using the \texttt{MatPESFlowMaker} class in \texttt{atomate2}.\cite{ganose2025atomate2}

The MACE model\cite{Batatia2022mace, Batatia2022Design} is then fine-tuned on the generated data using the \texttt{mace-torch} Python package using the LoRA method. We use the suggested default values for most hyperparameters, with a learning rate of $10^{-3}$ for 50 epochs, applying an \texttt{energy:force:stress} weight of \texttt{1:10:0.05} to the loss function.

Like most semi-local equivariant models, MACE is considerably less efficient to parallelize across multiple CPUs/GPUs for molecular dynamics simulations than linear models such as GrACE,\cite{lysogorskiy2025graphatomicclusterexpansion} limiting its applicability at the length and timescales required here (thousands of atoms over tens of nanoseconds). To overcome this, we perform knowledge distillation\cite{gardner2025distillationatomisticfoundationmodels, distill_method} of the fine-tuned MACE model into a simpler, linear graph atomic cluster expansion (GrACE) model. Despite its linear form, the FS variant of GrACE remains local and can be efficiently parallelized via domain decomposition in \texttt{LAMMPS},\cite{LAMMPS} yielding speedups exceeding three orders of magnitude relative to MACE.\cite{lysogorskiy2025graphatomicclusterexpansion}

For distillation, we generate training data by running 100 ps NpT molecular dynamics simulations at 1 atm using the fine-tuned MACE model, with the temperature ramped from 300 K to 3000 K. Simulations are initialized from all structures available for the compositions of interest in the Materials Project,\cite{horton2025accelerated} from which frames are sampled every picosecond. In addition, we add the 4,404 fine-tuning configurations obtained from AIMD as well as 10 dimer configurations per element pair encountered in the dataset, varying the bond length of the dimer from 1-7 \AA. This resulted in a dataset of 46,463 structures, spanning thermally perturbed crystals to liquid-like configurations. We label the energies, forces and stress of each configuration using the fine-tuned MACE model to ensure consistency of labels. This dataset is used to train the GrACE-FS potential with the \texttt{gracemaker} package, employing default training settings, loss functions and loss weights.

\subsection{Production Molecular Dynamics simulations}\label{sec:si_md}

We apply the fine-tuned MACE potential to run the MPMorph workflow to equilibrate representative amorphous configurations for all compositions of interest at 3000 K. NVT MD was run using the Atomic Simulation Environment (ASE) package,\cite{ase} using the Nos\'e-Hoover thermostat with a relaxation time of 100 fs and a time step of 1 fs. We then perform production MD simulations using the distilled GrACE-FS potential in \texttt{LAMMPS}, for which we use the MACE-generated amorphous structure as input, perform a short 20 ps NpT MD with the Nos\'e-Hoover thermostat and barostat with relaxation times of 100 and 1000 fs respectively and a time-step of 1 fs. This is followed by a 20 ps NVT MD, followed by a 20 ns NVT MD, collecting configurations and velocities every picosecond. The first 10\% of the trajectory is discarded when extracting transport coefficients. This workflow is run at 1500 K, 1750 K, 2000 K, 2250 K and 2500 K with 3 repeats each, with each repeat using a different MACE-equilibrated configuration as the starting point. We discard trajectories that do not reach the diffusive regime for all possible ion-correlation functions (slope of log correlation function vs log lag time deviating by more than 30\% from linearity over a full decade of simulation time), and compute all quantities in the barycentric (center of mass) frame of reference. 

To obtain the room-temperature diffusivity of Na and O, we fit an Arrhenius relation to the temperature dependent self-transport coefficients for Na and O. For compositions that do not natively contain both Na and O, we add \ce{Na2O} such that Na makes up 1-2\% of the atoms when packing the box with \texttt{packmol}, while prioritizing compositions that maintain global charge-neutrality and generate boxes targeting 1000 atoms. For example, a box of composition \ce{Na2Al19P19O77} with 1053 atoms is used to simulate the transport of Na and O in the \ce{AlPO4} coating. For compositions that allow for several possible dopant amounts within the 2\% tolerance (for example, both \ce{Na2Sc19P19O77} and \ce{Na2Sc39P39O157} can be used when considering \ce{ScPO4}), we pick the one closest to the 2\% limit (here \ce{Na2Sc19P19O77}, with Na at 1.7\% of the atoms). It should be noted that we do not fine-tune our model on data corresponding to the doped compositions. 

\subsection{Interatomic potential validation}\label{sec:si_validation}

For this study, a foundational MACE model (MP-ALOE) is fine-tuned, and further distilled into a smaller (linear) GrACE-FS model for performant molecular dynamics simulations. The training metrics for the foundational MACE model and the fine-tuned models are given in Table \ref{tab:si_traintesterrors}.

\begin{table}[t]
    \centering
    \begin{adjustbox}{max width=\textwidth}
    \begin{tabular}{l c c c}
        \toprule
        Model & Energy MAE (in meV/atom) & Force MAE (in meV/\AA) & Rel. Force RMSE \\
        \midrule
        MACE MP-ALOE & 146.6 & 1452.9 & 56.0\% \\
        Fine-tuned MACE & 26.4 & 227.2 & 8.8\% \\
        Distilled GrACE-FS & 69.7 & 325.2 & 12.5\% \\
        \bottomrule
    \end{tabular}
    \end{adjustbox}
    \caption{Metrics to quantify performance of the MACE potential with respect to the ground truth DFT test set. The metrics for the GrACE potential are measured with respect to the synthetic dataset generated using the fine-tuned MACE model. MAE: Mean Absolute Error. RMSE: Root Mean Squared Error.}
    \label{tab:si_traintesterrors}
\end{table}

\begin{figure}[p]
    \centering
    \includegraphics[width=\textwidth]{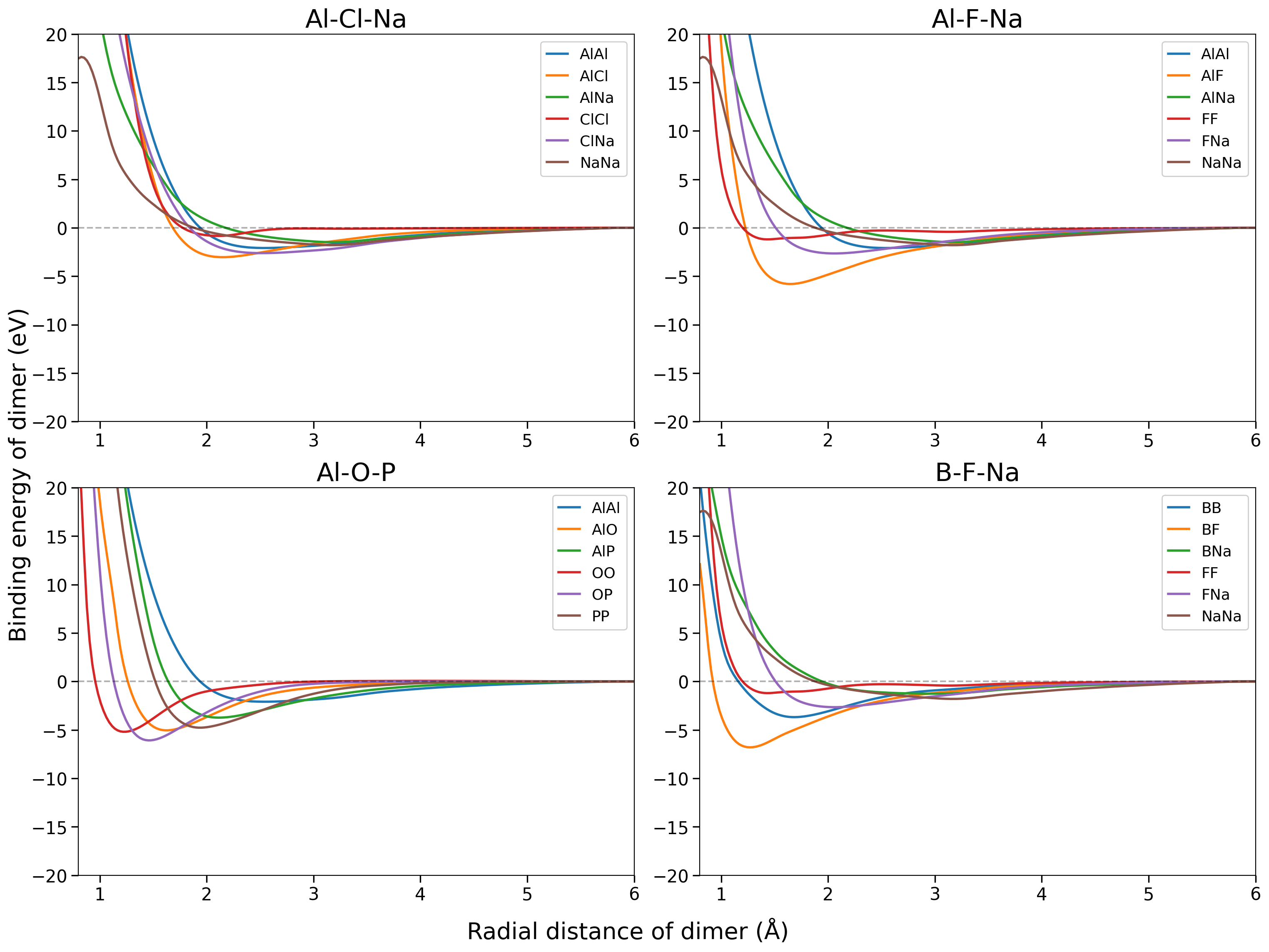}
    \caption{Plots of dimer binding energy vs bond length of dimer predicted with fine-tuned MACE/distilled GrACE potentials, part 1 of 6.}
    \label{fig:dimers_1}
\end{figure}

\begin{figure}[p]
    \centering
    \includegraphics[width=\textwidth]{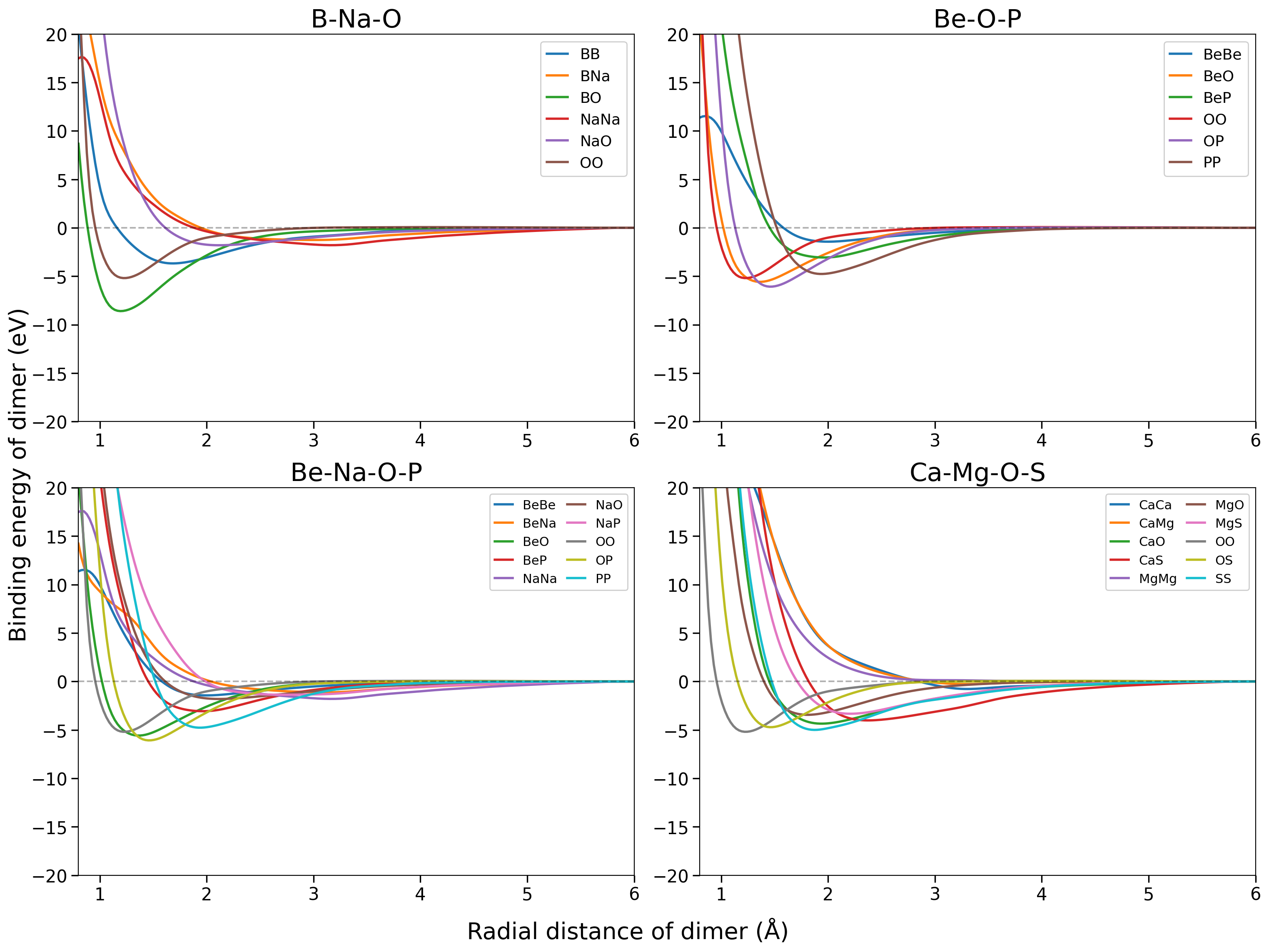}
    \caption{Plots of dimer binding energy vs bond length of dimer predicted with fine-tuned MACE/distilled GrACE potentials, part 2 of 6.}
    \label{fig:dimers_2}
\end{figure}

\begin{figure}[p]
    \centering
    \includegraphics[width=\textwidth]{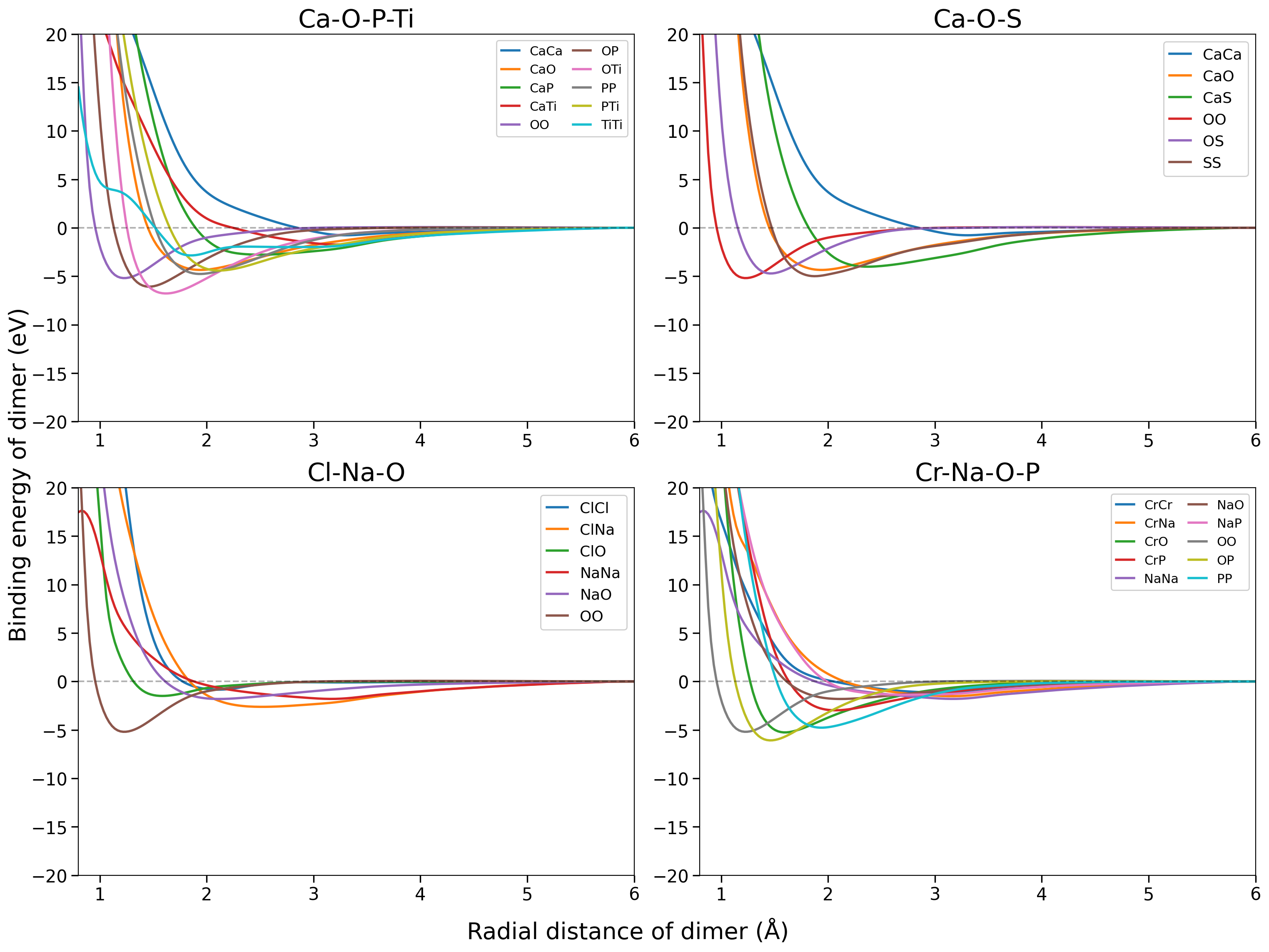}
    \caption{Plots of dimer binding energy vs bond length of dimer predicted with fine-tuned MACE/distilled GrACE potentials, part 3 of 6.}
    \label{fig:dimers_3}
\end{figure}

\begin{figure}[p]
    \centering
    \includegraphics[width=\textwidth]{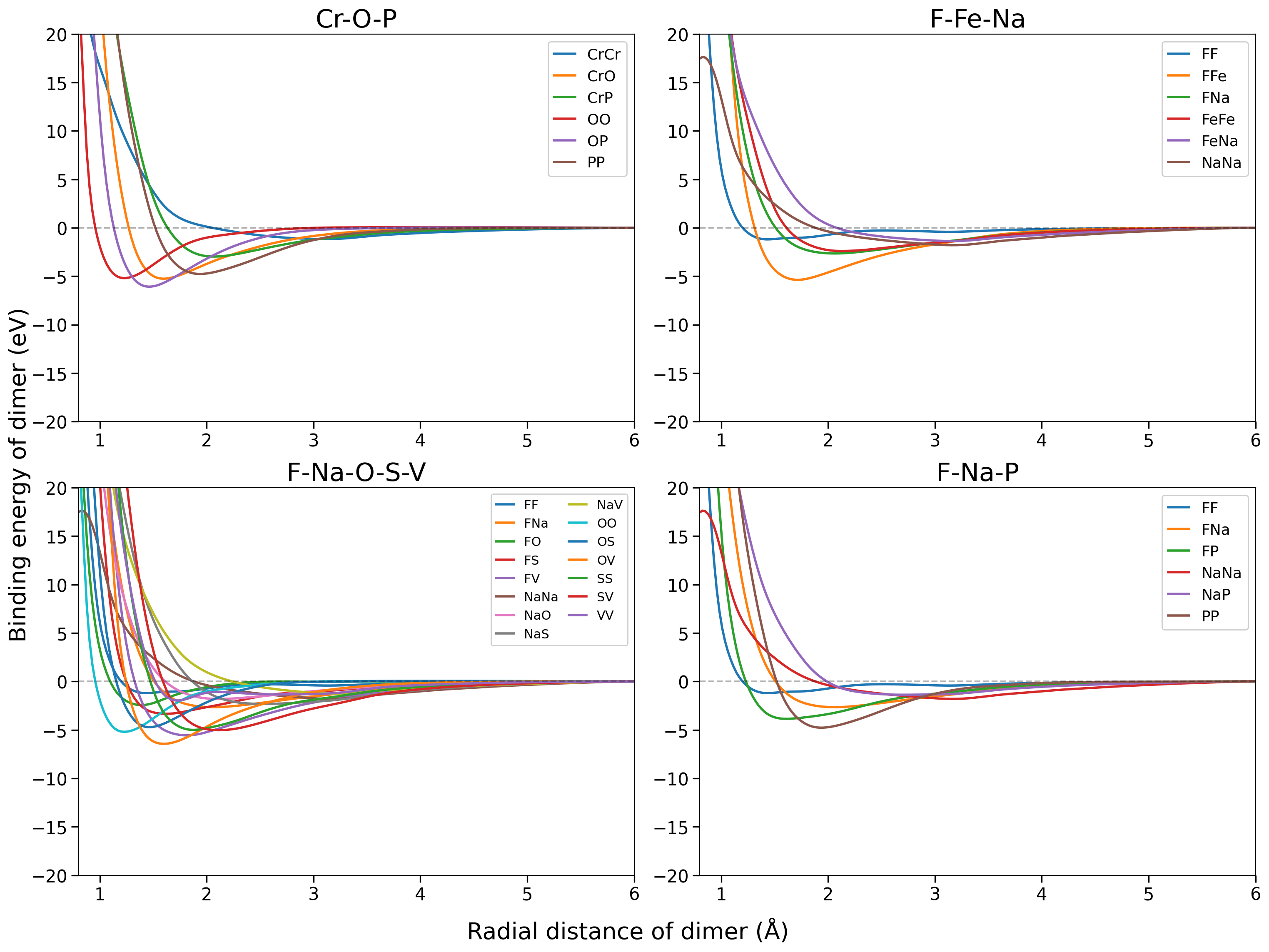}
    \caption{Plots of dimer binding energy vs bond length of dimer predicted with fine-tuned MACE/distilled GrACE potentials, part 4 of 6.}
    \label{fig:dimers_4}
\end{figure}

\begin{figure}[p]
    \centering
    \includegraphics[width=\textwidth]{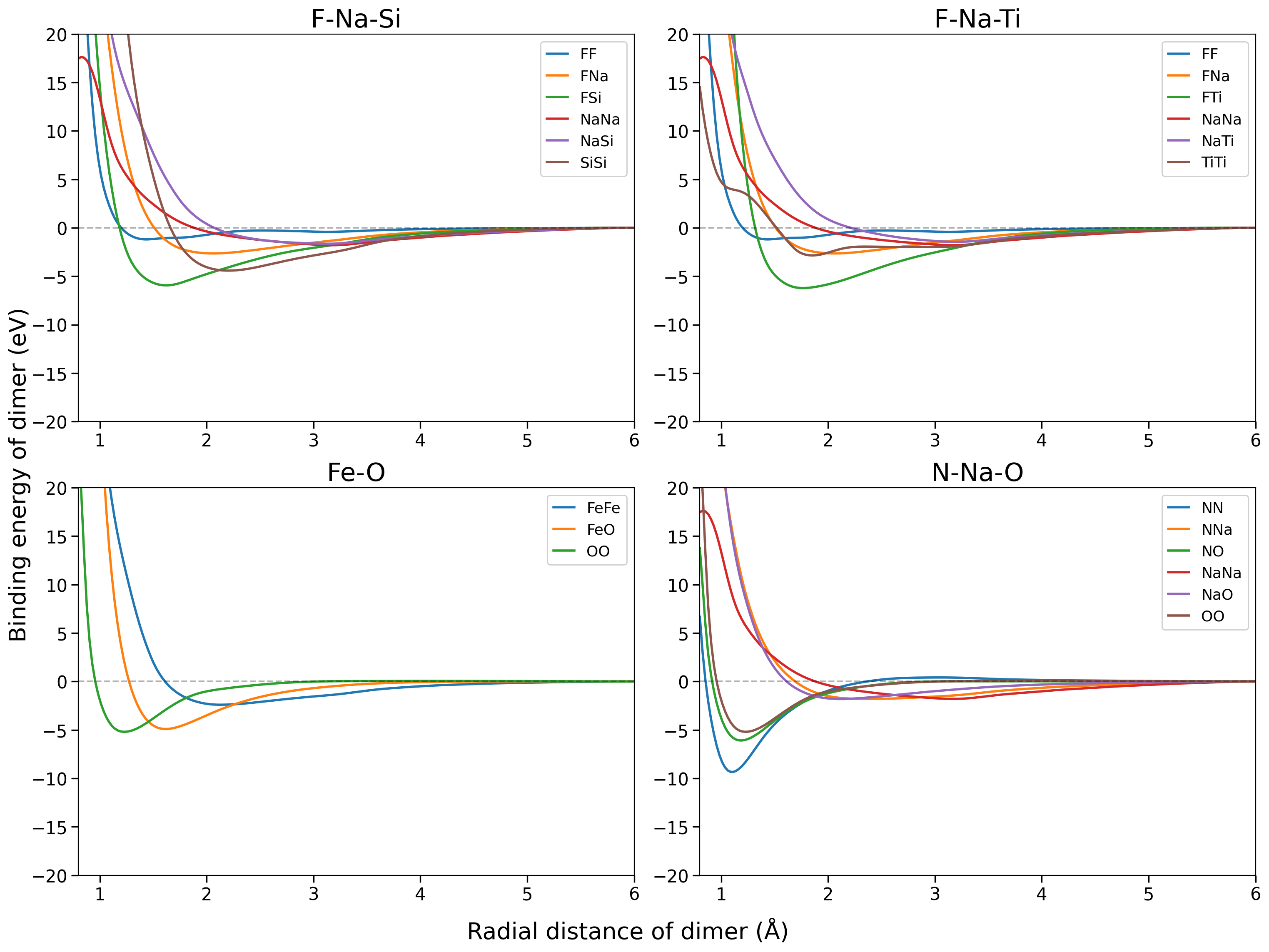}
    \caption{Plots of dimer binding energy vs bond length of dimer predicted with fine-tuned MACE/distilled GrACE potentials, part 5 of 6.}
    \label{fig:dimers_5}
\end{figure}

\begin{figure}[p]
    \centering
    \includegraphics[width=\textwidth]{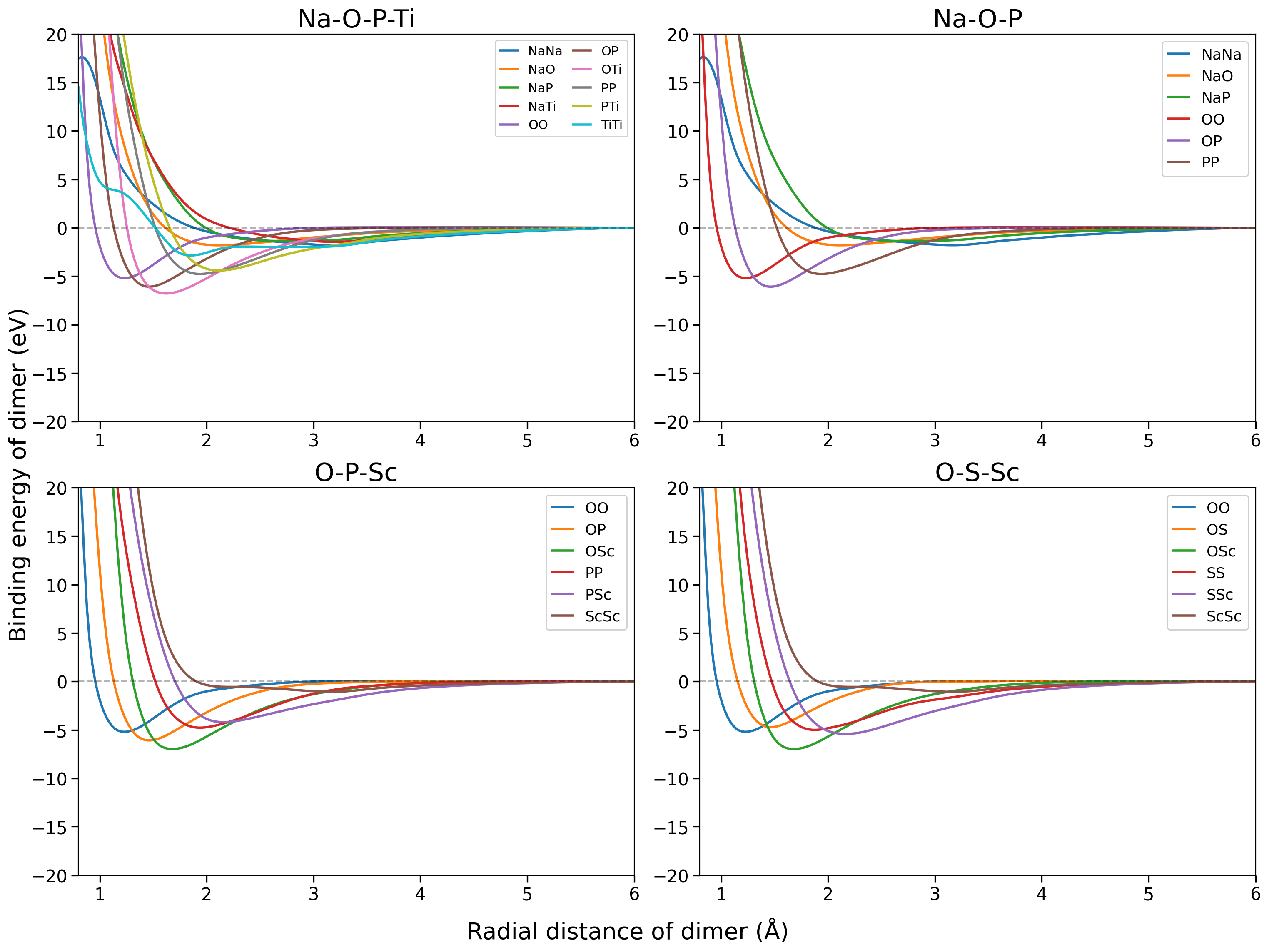}
    \caption{Plots of dimer binding energy vs bond length of dimer predicted with fine-tuned MACE/distilled GrACE potentials, part 6 of 6.}
    \label{fig:dimers_6}
\end{figure}

\begin{figure}[p]
    \centering
    \includegraphics[width=\textwidth]{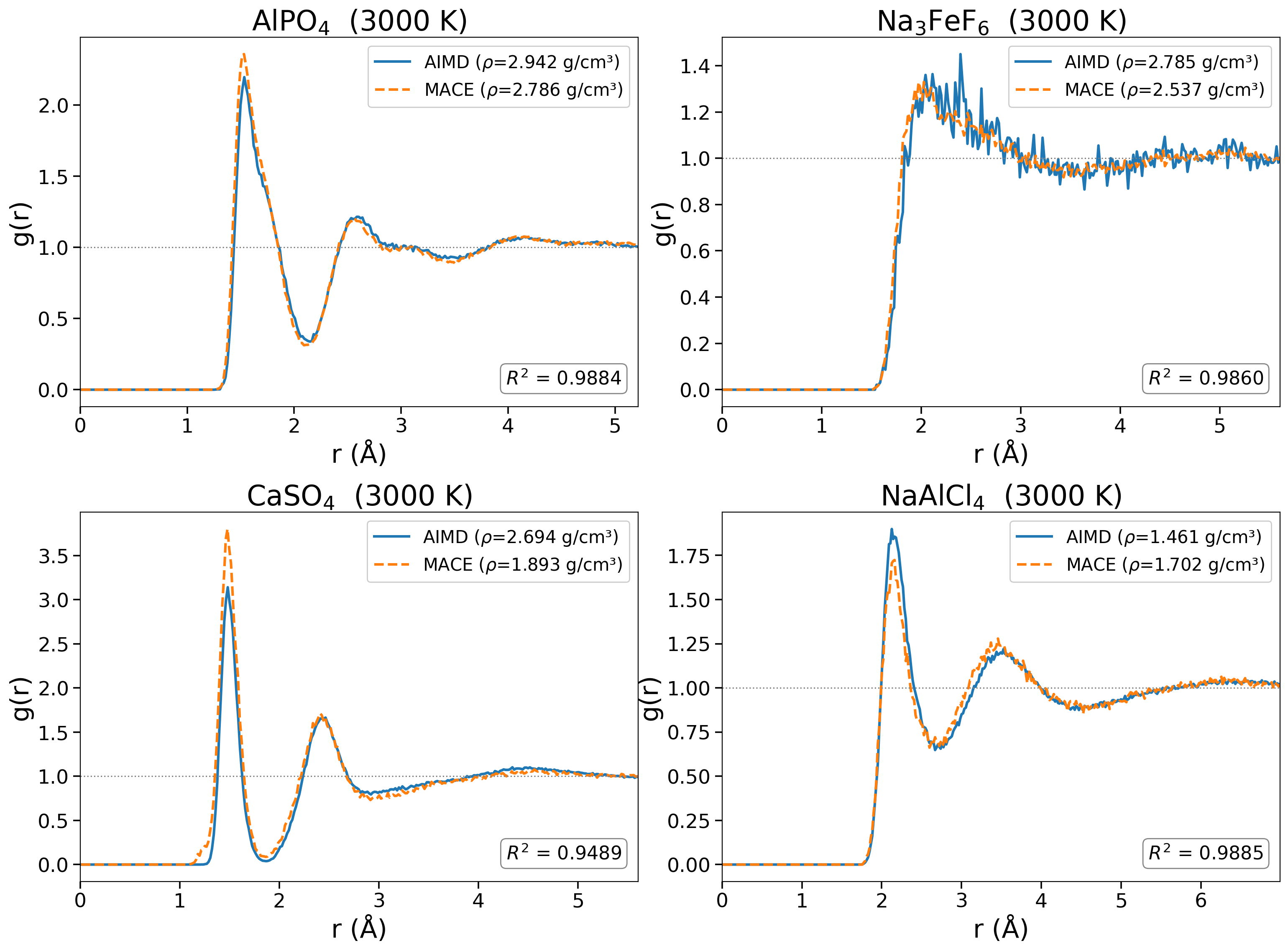}
    \caption{Radial Distribution Functions for selected compositions computed with the MPMorph workflow at 3000 K with AIMD (blue) and ML-MD with the fine-tuned MACE (orange), part 1 of 3.}
    \label{fig:rdf1}
\end{figure}

\begin{figure}[p]
    \centering
    \includegraphics[width=\textwidth]{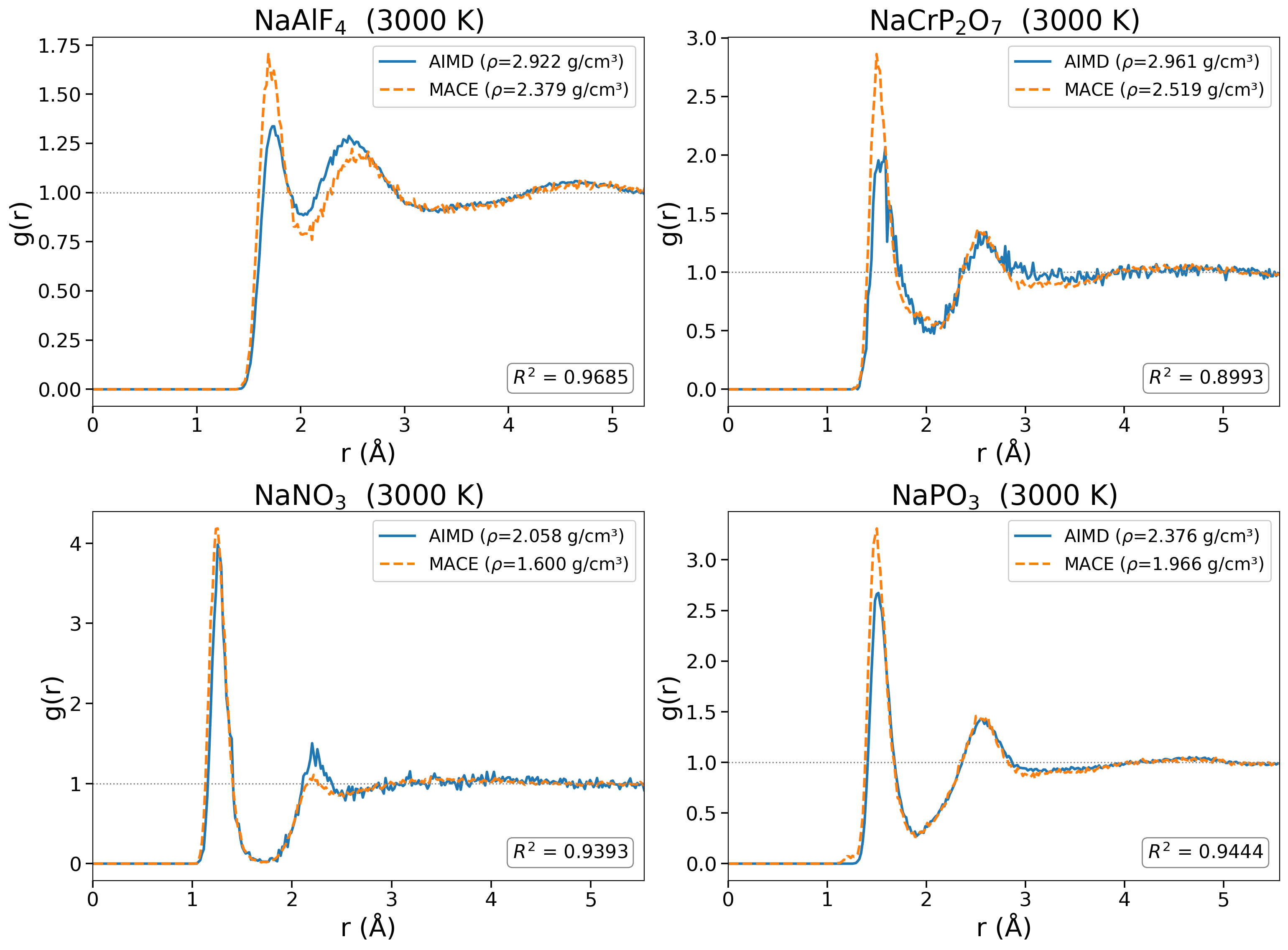}
    \caption{Radial Distribution Functions for selected compositions computed with the MPMorph workflow at 3000 K with AIMD (blue) and ML-MD with the fine-tuned MACE (orange), part 2 of 3.}
    \label{fig:rdf2}
\end{figure}

\begin{figure}[p]
    \centering
    \includegraphics[width=\textwidth]{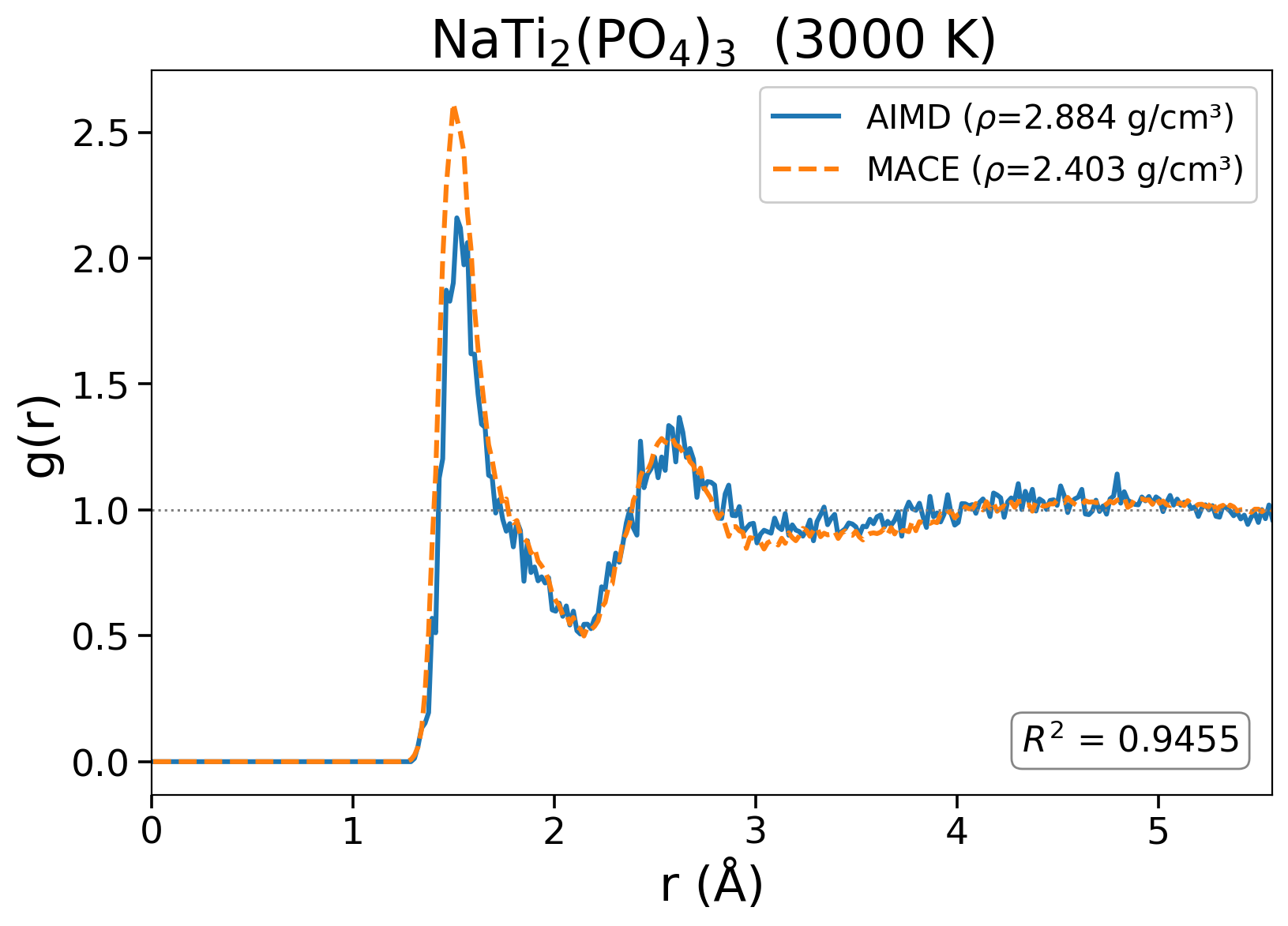}
    \caption{Radial Distribution Functions for selected compositions computed with the MPMorph workflow at 3000 K with AIMD (blue) and ML-MD with the fine-tuned MACE (orange), part 3 of 3.}
    \label{fig:rdf3}
\end{figure}

While the force MAE may appear significant, it is worth noting that the DFT dataset used to fine-tune the model (obtained through the MPMorph workflow) contains a large fraction of structures with force components $\geq$100 meV/\AA. The MAE does not account for the spread (or variance) in the quantity being measured, and the force MAEs presented here are in fact satisfactory for the dataset used, as evidenced by the relative force RMSE. Moreover, for stable molecular dynamics simulations, a smooth dimer interaction is desired with a well defined minimum and a repulsive region for short bond lengths.\cite{mlip_arena} Such plots are shown in Figs.~\ref{fig:dimers_1}-\ref{fig:dimers_6} for the fine-tuned MACE and GrACE models (which map onto the same curve due to the training data). In addition, to benchmark the fine-tuned MACE on amorphous structure simulation, we run the MPMorph workflow with ML-MD with the MACE potential on the same initial 100-atom cells that were used for the AIMD MPMorph. While the MACE equilibrated amorphous structures have different densities than the AIMD structures (mean absolute deviation of 17\%, ranging from 5\% for \ce{AlPO4} to 30\% for \ce{CaSO4}), we see good agreement on the features of the RDF (Figs.~\ref{fig:rdf1}-\ref{fig:rdf3}), specifically the position and relative intensities of the first and second peaks leading to $R^2$ scores over 0.9 for most compositions. The outlier \ce{NaCrP2O7} (not part of the transport set) can be explained by the difference of functionals used to generate the underlying data (GGA for the AIMD reference and r$^2$SCAN for MACE), which predict different bond lengths for some transition-metal cation environments. The general agreement of MACE with the AIMD reference here prompts us to use this potential for the narrow task presented in this study: generation of amorphous structures and simulation of ion dynamics in these structures for the compositions we fine-tuned the model on.

\subsection{Diffusion coefficients for the 15 representative materials}\label{sec:si_diffusion_table}

Table~\ref{tab:s1_na} and Table~\ref{tab:s2_o} report the MLIP-derived activation energy $E_a$ and extrapolated room-temperature diffusivity $D_{300K}$ for \ce{Na+} and \ce{O^{2-}}, respectively, for the 15 materials selected for the diffusivity study (main text, Section~\ref{sec:ion_diff}), obtained from the AIMD/MLIP workflow described in Section~\ref{sec:si_diffusion_workflow}. $D_{300K}$ error bounds are computed from the standard deviation of $\log D$ in the Arrhenius fit; no analogous uncertainty is available for $E_a$, except for the two entries noted in the table captions. Unlike the corresponding table in Ref.~\citenum{cheng2022materials}, we omit the room-temperature conductivity $C_{rt}$ and the Onsager transport coefficients $L_{NaNa}$ and $L_{OO}$, since these require a per-compound \ce{Na+}/\ce{O^{2-}} carrier concentration that is not available for this dataset; the values used for $L_{OO}$ in the main-text overpotential and retention-time analysis (Sections~\ref{sec:overpotential} and~\ref{sec:flux_transport}) instead assume a fixed, generic carrier concentration applied uniformly across compounds.

\begin{table}[h!]
\centering
\begin{tabular}{l c r l}
\toprule
Composition & $E_a$ (eV) & $D_{300K}$ (cm$^2$/s) & $D_{300K}$ error bound \\
\midrule
\ce{AlPO4} & 0.63 & $2.83\times10^{-14}$ & $5.43\times10^{-16}$, $1.48\times10^{-12}$ \\
\ce{Na3B11O18} & 0.91 & $1.72\times10^{-16}$ & $3.30\times10^{-19}$, $8.93\times10^{-14}$ \\
\ce{CaSO4} & 0.36 & $3.15\times10^{-9}$ & $1.39\times10^{-9}$, $7.14\times10^{-9}$ \\
\ce{CaBePO4F} & 0.40 & $1.5\times10^{-12}$ & $7.8\times10^{-13}$, $2.9\times10^{-12}$ \\
\ce{Cr(PO3)3} & 0.39 & $1.42\times10^{-9}$ & $7.21\times10^{-10}$, $2.80\times10^{-9}$ \\
\ce{ScPO4} & 0.56 & $4.48\times10^{-13}$ & $4.77\times10^{-15}$, $4.21\times10^{-11}$ \\
\ce{NaAlCl4} & 0.23 & $1.39\times10^{-7}$ & $5.49\times10^{-8}$, $3.54\times10^{-7}$ \\
\ce{NaAlF4} & 0.32 & $4.66\times10^{-7}$ & $3.12\times10^{-7}$, $6.96\times10^{-7}$ \\
\ce{Na3FeF6} & 0.35 & $5.50\times10^{-9}$ & $3.48\times10^{-9}$, $8.70\times10^{-9}$ \\
\ce{NaB3O5} & 0.62 & $2.17\times10^{-13}$ & $5.30\times10^{-14}$, $8.90\times10^{-13}$ \\
\ce{NaNO3} & 0.20 & $3.79\times10^{-7}$ & $2.08\times10^{-7}$, $6.89\times10^{-7}$ \\
\ce{NaPO3} & 0.47 & $3.17\times10^{-11}$ & $3.38\times10^{-13}$, $2.98\times10^{-9}$ \\
\ce{TiO2} & 0.40 & $8.36\times10^{-10}$ & $6.95\times10^{-10}$, $1.01\times10^{-9}$ \\
\ce{Al2O3} & 0.74 & $8.26\times10^{-15}$ & $7.77\times10^{-15}$, $8.79\times10^{-15}$ \\
\ce{V2O5} & 0.80 & $7.89\times10^{-17}$ & $2.97\times10^{-17}$, $2.09\times10^{-16}$ \\
\bottomrule
\end{tabular}
\caption{Calculated activation energy $E_a$ and extrapolated room-temperature diffusivity $D_{300K}$ for Na$^+$ diffusion. $D_{300K}$ error bounds are computed from the standard deviation of $\log D$ in the Arrhenius fit; for \ce{CaBePO4F} they are propagated from the uncertainty in $E_a$ ($\pm$0.02 eV). No uncertainty is available for $E_a$ for the other entries.}
\label{tab:s1_na}
\end{table}

\begin{table}[h!]
\centering
\begin{tabular}{l c r l}
\toprule
Composition & $E_a$ (eV) & $D_{300K}$ (cm$^2$/s) & $D_{300K}$ error bound \\
\midrule
\ce{AlPO4} & 0.69 & $4.85\times10^{-16}$ & $9.29\times10^{-18}$, $2.53\times10^{-14}$ \\
\ce{Na3B11O18} & 1.41 & $2.21\times10^{-22}$ & $2.76\times10^{-26}$, $1.77\times10^{-18}$ \\
\ce{CaSO4} & 0.87 & $1.03\times10^{-17}$ & $5.49\times10^{-18}$, $1.94\times10^{-17}$ \\
\ce{CaBePO4F} & 0.49 & $3.00\times10^{-10}$ & $1.36\times10^{-10}$, $6.60\times10^{-10}$ \\
\ce{Cr(PO3)3} & 0.77 & $7.9\times10^{-18}$ & $5.7\times10^{-18}$, $1.1\times10^{-17}$ \\
\ce{ScPO4} & 1.04 & $9.31\times10^{-18}$ & $2.67\times10^{-21}$, $3.25\times10^{-14}$ \\
\ce{NaAlCl4} & 0.32 & $1.84\times10^{-9}$ & $2.97\times10^{-10}$, $1.14\times10^{-8}$ \\
\ce{NaAlF4} & 0.47 & $2.95\times10^{-11}$ & $2.12\times10^{-11}$, $4.12\times10^{-11}$ \\
\ce{Na3FeF6} & 0.34 & $8.61\times10^{-9}$ & $6.65\times10^{-9}$, $1.11\times10^{-8}$ \\
\ce{NaB3O5} & 1.03 & $5.70\times10^{-19}$ & $6.57\times10^{-20}$, $4.94\times10^{-18}$ \\
\ce{NaNO3} & 0.26 & $5.69\times10^{-8}$ & $4.88\times10^{-8}$, $6.63\times10^{-8}$ \\
\ce{NaPO3} & 0.85 & $6.34\times10^{-15}$ & $5.25\times10^{-15}$, $7.65\times10^{-15}$ \\
\ce{TiO2} & 0.88 & $3.41\times10^{-16}$ & $1.72\times10^{-16}$, $6.79\times10^{-16}$ \\
\ce{Al2O3} & 1.32 & $6.04\times10^{-23}$ & $1.07\times10^{-23}$, $3.40\times10^{-22}$ \\
\ce{V2O5} & 0.88 & $1.13\times10^{-17}$ & $1.33\times10^{-18}$, $9.56\times10^{-17}$ \\
\bottomrule
\end{tabular}
\caption{Calculated activation energy $E_a$ and extrapolated room-temperature diffusivity $D_{300K}$ for O$^{2-}$ diffusion. $D_{300K}$ error bounds are computed from the standard deviation of $\log D$ in the Arrhenius fit; for \ce{Cr(PO3)3} they are propagated from the uncertainty in $E_a$ ($\pm$0.01 eV). No uncertainty is available for $E_a$ for the other entries.}
\label{tab:s2_o}
\end{table}

Of the 15 materials in Tables~\ref{tab:s1_na} and \ref{tab:s2_o}, 13 are part of our computational screen and are further characterized by their voltage stability window and reaction energies against representative cathodes and electrolytes in the companion dataset (\path{na_coatings_full_database.csv}), which reports these quantities for all 14,951 candidates considered in the screen. \ce{CaBePO4F} (6.3 meV/atom above the hull) and \ce{Na3B11O18} were selected from outside the screen. Stability and transport are assessed independently and shown to be two uncorrelated descriptors: the three compounds that meet both transport criteria at $l_c = 10$ nm (\ce{Al2O3}, \ce{NaB3O5} and \ce{Cr(PO3)3}) each fall outside one of the stability tiers, the first two on the oxidation limit and the last on the chemical reactivity threshold.

\section{Density Functional Theory calculations}\label{sec:si_dft}

DFT single-point calculations and \textit{ab initio} molecular dynamics (AIMD) calculations were performed using the Vienna Ab-Initio Simulation Package (VASP) version 6.3.2.\cite{kresse1996vasp3, kresse1996vasp4} The Perdew-Burke-Ernzerhof (PBE) formulation of generalized gradient approximation (GGA)\cite{perdew1996generalized} with projector-augmented wave formalism\cite{blochl1994projector, kresse1999ultrasoft} was employed for formation energy and phase diagram computations, as well as \textit{ab initio} molecular dynamics. For the energies needed to compute phase diagrams, settings consistent with the Materials Project were used: structural relaxations were performed until the total energy was converged to within $5\times 10^{-4}$ eV and forces were converged within 0.05 eV/\AA; these calculations used a plane-wave energy cutoff of 520 eV with Gaussian smearing of the Fermi surface with a width of 0.05 eV. A k-point density of 64 points per \AA$^{-3}$ was used to sample the Brillouin zone. Due to the large supercells used for \textit{ab initio} MD, only the $\Gamma$-point was sampled and calculations were done without spin-polarization. For fine-tuning the MACE potential, energies, forces and stresses were computed with settings consistent with the MatPES dataset using the \texttt{MatPESFlowMaker} class of \texttt{atomate2}: first a GGA calculation was performed, and the computed \texttt{WAVECAR} used as the initial guess for a meta-GGA calculation with the r$^2$SCAN functional.\cite{r2scan} Both calculations used a plane-wave energy cutoff of 680 eV, a k-spacing of 0.2 \AA$^{-1}$ to sample the Brillouin zone, and were spin-polarized.

\clearpage

\end{document}